\documentclass[11pt]{article}
\usepackage[margin=2.5cm]{geometry}
\usepackage{amsmath,amssymb}
\usepackage{graphicx}
\usepackage{booktabs}
\usepackage{array}
\usepackage{xcolor}
\usepackage[authoryear,round]{natbib}
\usepackage[colorlinks=true,linkcolor=blue!50!black,citecolor=blue!50!black,urlcolor=blue!50!black]{hyperref}
\usepackage{caption}
\usepackage[title]{appendix}

\newcommand{\figorbox}[2]{\IfFileExists{#1}{\includegraphics[width=#2]{#1}}{\fbox{\parbox[c][4cm][c]{0.8\textwidth}{\centering\small Figure file \texttt{\detokenize{#1}} not yet added}}}}
\newcommand{\vu}{\mathbf{u}}

\title{An oxygen brake on flame spread in an idealized\\ two-dimensional pine-needle fuel bed}
\author{K. Speer\\ \small Earth Research Institute, University of California, Santa Barbara, CA 93106-3060}
\date{}
\begin{document}
\maketitle

\begin{abstract}
We use an idealized two-dimensional model of a combustion front spreading downwind through an open-air porous fuel bed resembling pine needles (bed depth 10~cm) to find how thermal expansion of the gas, the wind inside the bed and fluctuating heat release shape the front and set its speed in a steady wind. The low-Mach-number equations are solved for the gas in and above the bed, with separate gas and solid temperatures, drag, buoyancy, oxygen, radiation and prescribed eddy mixing. The fuel bed slides upwind at a rate set by a controller so that the front stays in place, and the inflow wind is computed over the partly burned fuel leaving the domain upstream, so that the controlled fire reproduces a freely spreading one to within 5\%. Two modes of burning are investigated, an in-bed mode without pyrolysis and a surface mode in which the needles pyrolyze and the volatiles burn in a gas-phase flame, which can also heat the fuel from above. The mean flame is a steady sheet just above the bed, and a linear stability analysis shows that the eddy viscosity, numerical diffusion and the short path over the bed keep it from puffing, so the model is best thought of as a mean-flow model with imposed conditions. With a flame, at a reference wind of 1.5~m/s, the front spreads at about 0.1~m/s with a nearly flat leading edge, and thermal expansion slows it strongly. Without expansion the fire spreads 3.6 times faster and releases six times as much heat. Gas released and heated in the bed blows out of its top and keeps air from the burning zone, so oxygen in the bed falls to zero and the volatiles burn only in a flame held above the fuel. This oxygen brake is the largest of the thermodynamic effects tested. It is strongest in light wind and heavy fuel, and weakest in strong wind and light fuel. With expansion, the ratio of the gas released in the bed to the air supplied through it is set by the wind alone. With in-bed burning, without a flame, the spread rate is proportional to the wind, $R\approx0.8\,(\rho_0c_p/\rho_{s0}c_s)\,u_b\approx0.006\,U_\mathrm{ref}$ while the buoyant plume stands up and draws air from ahead; at higher wind (up to 5~m/s) the plume is laid over the fuel, the leading edge tilts strongly and spread nearly doubles. In the in-bed fire, by contrast, the thermal expansion-driven flow increases spread 28\% by pushing hot gas forward through the bed against the plume's indraft, while it also cuts the oxygen in the bed and deepens the flaming zone. Freely spreading in-bed fires with low Byram number (0.35--0.9), a range where large-eddy simulations find the plume close to attaching to the ground, alternate between runs and stalls. The fire runs while its plume leans over the fuel and stalls when the plume stands up and draws air back through the bed. Thermal expansion weakens the swings between runs and stalls and could play a similar role in real 3D fires. 

\end{abstract}

\paragraph{Plain Summary} When wind drives a fire through a bed of fallen pine needles, the heated gas in and above the bed expands, and we expected this expansion to push hot gas ahead of the fire and help it spread. We tested that idea with a simplified computer model of a slice through such a fire. When the needles burn inside the bed without a flame above it, expansion does push hot gas forward and speeds the fire a little. But when the needles give off flammable gases that burn in a flame, as in most real outside fires, expansion works the other way, with the gas streaming out of the bed keeping fresh air away from the fuel. So the flame is starved of oxygen and the fire spreads much more slowly than it otherwise would. This oxygen brake was the strongest effect we found, and it was strongest in light winds and heavy fuel. The model also showed that in light to moderate winds the fire does not spread evenly. It runs while its smoke plume leans over the fuel ahead, then stalls when the plume stands up and draws air back through the needles. Because the model is two-dimensional and simplified, how often this happens depends in the model on the size of the area simulated, so its timing is still an open question. These results point to processes to look for in real fires rather than to exact spread rates.

\section{Introduction}

The shape of a surface fire front in a fuel bed reflects how heat reaches unburned fuel ahead of it. In a pine-needle bed the wind inside the bed is a fraction of the wind above it, set by the bed's porosity \citep{Bebieva2021}, and it carries hot gas into the fuel at the base of the front. Above the bed, hot gases are swept forward over the surface by the wind and by the intermittent, flickering extension of the flame, which brings flame contact to fuel just ahead of the front \citep{Finney2015,Tang2017,Tang2019}. In a one-dimensional model, this forward spread of hot gas can be represented as a lateral eddy diffusivity of order 0.1--1~m$^2$/s, tied to the larger eddies of the canopy and to the flame itself, and the spread rate then grows as the square root of that diffusivity \citep{Bebieva2020}. The relative strength of buoyancy and wind is commonly measured by Byram's convective number \citep{Byram1959}, with wind-driven and plume-dominated regimes of propagation \citep{MorvanFrangieh2018}.

Laboratory burns of pine-needle beds show that the flow through the bed controls how the needles burn. The heat release rate depends on the permeability of the bed and on the flow imposed through it \citep{Simeoni2011,Santoni2014}, and in spreading fires the flow drawn through the bed toward the flame grows with the porosity \citep{CampbellLochrie2021}. Above the bed, a wind-driven flame can attach to the surface downstream, and the local heating of that surface peaks near the transition between attached and detached flames \citep{TangMillerGollner2017,Verma2022}. Physics-based models describe these processes at several scales. Multiphase models of spread through vegetation, first in two dimensions, show the flow that the fire induces in and around the fuel \citep{Porterie2000,MorvanDupuy2004}. Three-dimensional models such as FIRETEC \citep{lin-rei-col-win2002} and WFDS \citep{mel-jen-gou-che2007} couple the burning fuel to the atmospheric flow, as coupled weather--fire models do at larger scales \citep{cla-jen-coe-pac1996a,coen2018some}. At the other end, flame-scale simulations now follow pyrolysis, the gas-phase flame and char oxidation inside the fuel bed \citep{Ahmed2024}. Interactions between the fire and the atmosphere also produce dynamic modes of spread that operational spread models do not capture \citep{SharplesHilton2020}. All these models include the expansion of heated gas, but we are not aware of a study that isolates its effect on the spread of an open wildland fire burning with a diffusion flame.

\begin{figure}[t]
\centering
\figorbox{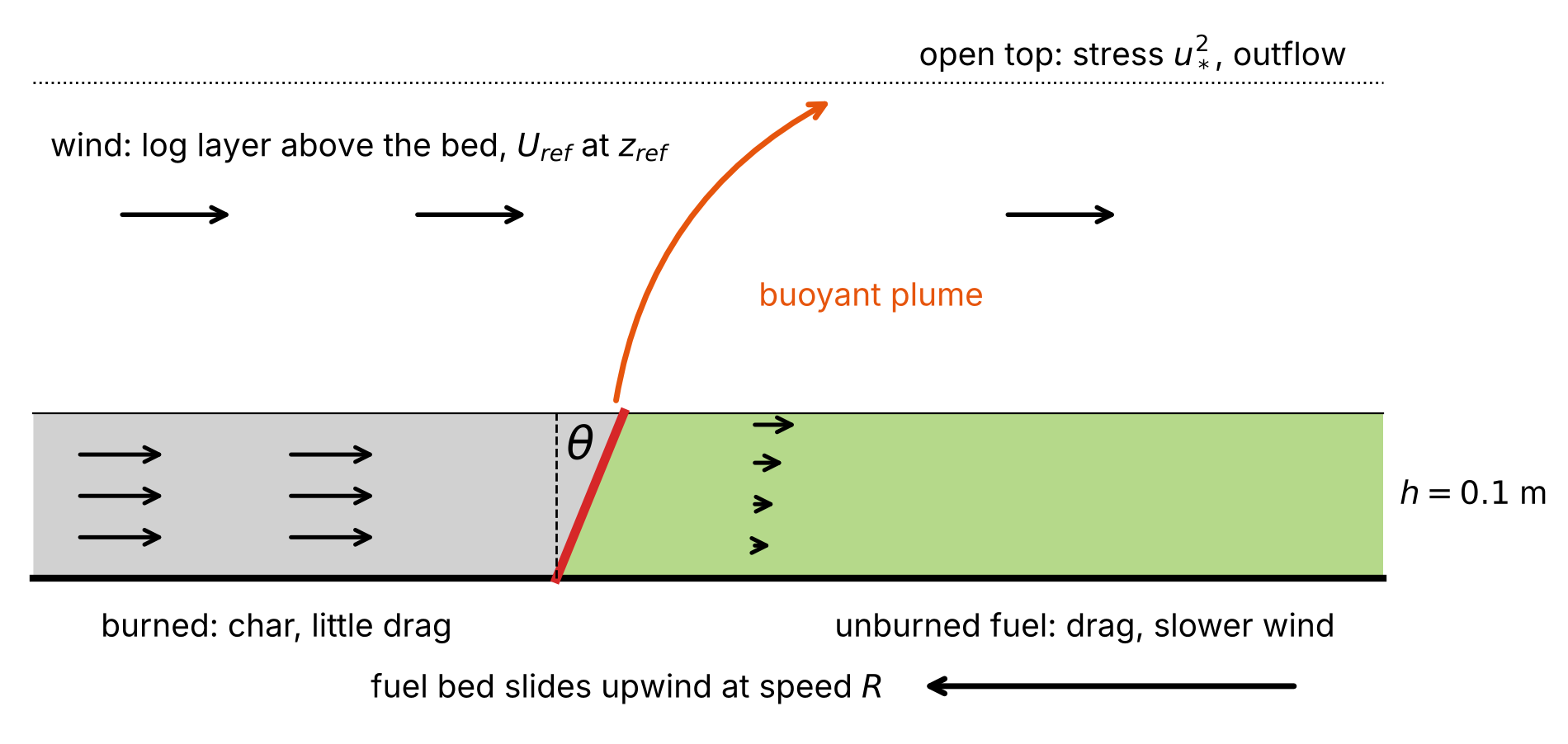}{0.95\textwidth}
\caption{Model domain in the frame moving with the front. The fuel bed (depth $h=0.1$~m) slides upwind at speed $R$, chosen so that the front stays in place. Wind enters on the left over the partly burned fuel the fire leaves behind, and slows inside the unburned fuel because of drag. The front (red) is tilted by an angle $\theta$ from vertical and a buoyant plume rises from the burning zone. A constant stress $u_*^2$ is applied at the open top.}
\label{fig:schematic}
\end{figure}

Our questions posed here are: what angle, or more generally what shape, does the front take in a steady wind under various conditions, and what are the roles of (i) the wind profile inside the fuel bed, (ii) thermal expansion of the gas, and (iii) fluctuating heat release, including any steady streaming it drives? To isolate these we use an idealized two-dimensional model. The bed is 10~cm deep and open at the top, the fuel slides into the wind so that the front stays in the domain, and the model runs until the front settles (Fig.~\ref{fig:schematic}). We do not aim to reproduce any particular pine-needle fire; instead, the model is built around realistic parameters for such beds, so that the problem stays relevant to real fires. Mixing is deliberately simple: eddy and flame-contact mixing are prescribed coefficients, consistent with measured values, rather than a turbulence closure. The model therefore describes the mean flow of a fire, not its eddies.

Two forms of the chemistry separate two ways heat reaches the fuel. In the first (version 1) the fuel burns inside the bed and heat is carried forward through the bed. We call this the in-bed mode. In the second (version 2) the needles pyrolyze and the volatiles burn in a gas-phase flame, which also heats the bed from above. This is the surface mode. The thermal-expansion question is posed most cleanly in the first form, where expansion acts on a simple burning zone. The second form shows how much the flame changes the result. We began with the expectation that expansion would push hot gas ahead of the burning zone and so speed up the front and change its shape. That holds, modestly, for in-bed burning. With a flame the main effect of expansion is instead on the oxygen supply, and it slows the spread rate.

Table~\ref{tab:versions} lists the model versions and cases. Version 1 refers to in-bed burning, 2.0 to the flame chemistry, and 2.1 to the corrected inflow used with either. We begin with the scaling that frames the model (Section~\ref{sec:scaling}), the equations and numerics (Sections~\ref{sec:model} and~\ref{sec:numerics}). The results follow (Section~\ref{sec:results}) and we finish with a discussion (Section~\ref{sec:discussion}). The development of the model and the tests of its numerics are in Appendix~\ref{app:model}, and the stability calculation for the flame sheet in Appendix~\ref{app:stability}.

\section{Scaling}\label{sec:scaling}

This section separates two systems: scales of a real, turbulent fire, which set the questions, and scales of the modeled mean-flow system, which set what the model can answer. It ends with the results the scaling anticipates.

\subsection{Basic scales of the bed}

We take a pine-needle bed with packing ratio $\beta=0.03$ (the fraction of the bed volume occupied by needles, so that the porosity, the fraction occupied by gas, is $\phi=1-\beta=0.97$), surface-to-volume ratio $\sigma=5000$~m$^{-1}$ (needle diameter $d=4/\sigma=0.8$~mm), particle density $\rho_p=550$~kg~m$^{-3}$ and hence fuel bulk density $\rho_{s0}=16.5$~kg~m$^{-3}$; the fuel load is $M=\rho_{s0}h=1.65$~kg~m$^{-2}$. The packing ratio is typical of pine litter with the load somewhat above the 1~kg~m$^{-2}$ common in prescribed fires, which at the same packing would be a 6~cm bed. Table~\ref{tab:scales} lists the resulting scales for a wind of order 1~m/s. Three conclusions shaped the model:

\begin{itemize}
\item The Mach number is about 0.003, so the low-Mach-number equations \citep{RehmBaum1978} describe the mean flow accurately. Thermal expansion is not a compressibility effect and it enters through the divergence of the velocity, with gas leaving the hot zone about four times faster than it enters.
\item The Froude number $U^2/(gh\,\Delta T/T_0)\approx0.3$, so buoyancy is as strong as the wind at the scale of the bed.
\item The heat capacity of the dry solid fuel ($\rho_s c_s\approx 3\times10^4$~J~m$^{-3}$~K$^{-1}$) is 20--40 times that of the gas in the pores, and the gas--solid exchange time (1--2~s) is comparable to the time the fuel spends in the reaction zone, while gas crosses that zone in about 0.05~s. Gas and solid temperatures are therefore carried separately.
\end{itemize}

\begin{table}[t]
\centering
\caption{Scales for the bed and flow (pine-needle bed, $\beta=0.03$, $\sigma=5000$~m$^{-1}$, wind of order 1~m/s).}
\label{tab:scales}
\small
\begin{tabular}{>{\raggedright\arraybackslash}p{6.2cm}>{\raggedright\arraybackslash}p{3.4cm}>{\raggedright\arraybackslash}p{5.2cm}}
\toprule
Quantity & Value & Consequence \\
\midrule
Mach number $U/c$ & 0.003 & low-Mach equations \\
Froude number $U^2/(gh\,\Delta T/T_0)$ & 0.34 & buoyancy \\
Bulk Richardson number $gh\,\Delta T/(T_0U^2)=1/\mathrm{Fr}$ & about 3 & hot gas under cool air, buoyancy outweighs shear \\
Shear-layer Reynolds number $\Delta U\,\delta_\omega/\nu_t$ ($\Delta U\approx1$ m/s, $\delta_\omega\approx0.1$ m) & about 20 & eddy viscosity damps waves shorter than the layer \\
Buoyant velocity $(gh\,\Delta T/T_0)^{1/2}$ & 1.7 m/s & comparable to the wind \\
Needle Reynolds number & 4--25 & linear plus quadratic drag \\
Gas--solid exchange time $\rho_p c_s d/4h_c$ & 1--2 s & two temperatures \\
Radiation extinction $\kappa_s=\sigma\beta/4$ & 37 m$^{-1}$ (path 2.7 cm) & optical depth $\kappa_s h\approx 4$ \\
Wind needed for complete burning at $R=1$ cm/s & 0.6 m/s & comparable to in-bed wind; oxygen limits burning \\
Expansion ratio $T_b/T_0$ & about 4 & expansion flow of order 1 m/s \\
Heat-capacity ratio $\epsilon=\rho_0c_p/\rho_{s0}c_s$ & 0.043 & sets the in-bed spread rate \\
Sound wavelength at 100 Hz (hot gas) & 7 m & bed acoustically compact \\
\bottomrule
\end{tabular}
\end{table}

\subsection{Turbulent fire scaling}\label{sec:turbscale}

\paragraph{Buoyancy flux and Byram's number.} A simple scaling for a fire plume starts from the fuel load $M$, heat of combustion $H_c$ and burnout time $\tau$, the time a point keeps burning (also the flame residence time discussed by \citealp{Finney2021}). Burnout times measured pixel by pixel in infrared imagery of prescribed fires are highly variable, from seconds to minutes, with broad distributions that depend on the fuel \citep{Currie2019}; we take $\tau=10$~s as representative. This gives a heat flux and buoyancy flux per unit area
\begin{equation}
H=\frac{M H_c}{\tau},\qquad B=\frac{g\,H}{\rho_0 c_p T_0},
\end{equation}
and, with $\tau$, a length scale and vertical velocity $L_B=(B\tau^3)^{1/2}$ and $w_B=(B\tau)^{1/2}$. $L_B$ is a plume scale, the height reached in the time $\tau$ by a plume rising from a burning area of that intensity; it is not a flame length. For a laboratory bed, $H\approx1$--3~MW~m$^{-2}$ and $B\approx30$--75~m$^2$~s$^{-3}$, typical of wildland values, but $L_B\approx200$--300~m is enormous compared with the flaming zone, which is a few tenths of a meter deep. Small burn areas are more properly scaled as a point source, but larger fires form a line source, and the relevant flux is the buoyancy flux per unit length of fireline,
\begin{equation}
F=\frac{g\,Q}{\rho_0 c_p T_0},\qquad w_F=F^{1/3},\qquad N_C=\frac{2F}{U^3},
\label{eq:NC}
\end{equation}
where $Q$ is the heat release per unit length of fireline and $N_C$ is the two-dimensional form of Byram's convective number. Wind-driven fires have $N_C\lesssim1$, plume-dominated fires $N_C\gtrsim1$ \citep{MorvanFrangieh2018}. The model computes $Q$ directly. In the in-bed fire $Q$ counts only the heat released in the bed, half the total, so $N_C$ there is half the value based on total intensity.

\paragraph{Flame contact and turbulent diffusion.} The flame zone of a spreading fire is unsteady: buoyancy drives instabilities that make the flame lift off the fuel and fall back onto it, and these bursts of flame contact ignite fine fuel ahead of the front \citep{Finney2015,Tang2017}. Over many such events the forward transport of heat looks like a diffusion with coefficient $K\sim fl^2$, with $f$ the flicker frequency and $l$ the extension of the bursts, of order 0.1~m$^2$/s \citep{Bebieva2020}. In a one-dimensional model of this kind the spread rate is that of a reaction--diffusion front \citep{Fisher1937},
\begin{equation}
R_s\approx c_s\sqrt{\frac{K}{\tau_{ig}}},\qquad \tau_{ig}=\frac{\rho_{s0}c_s(T_p-T_0)}{H_v(T_f-T_p)},
\label{eq:Rs}
\end{equation}
where $\tau_{ig}$ is the time for hot gas at $T_f$ to heat fuel to pyrolysis at $T_p$ through the exchange coefficient $H_v$, and $c_s=2$ in the classical case. For a needle bed in flame gas ($T_f\approx1500$~K, $T_p\approx650$~K, $H_v\approx2\times10^4$~W~m$^{-3}$~K$^{-1}$), $\tau_{ig}\approx0.7$~s, and with $K=0.006$--0.1~m$^2$/s Eq.~(\ref{eq:Rs}) gives $R_s\approx0.2$--0.8~m/s. We call this the surface mode.

\paragraph{Convection through the bed.} Inside the bed, hot gas is carried into the fuel by the in-bed wind $u_b$. A heat balance on the fuel ahead of the front, in the spirit of \citet{Rothermel1972}, equates the heat needed to bring fuel to ignition with the heat carried forward by the gas:
\begin{equation}
R_b\,\rho_{s0}c_s(T_{ig}-T_0)\approx c_b\,\rho_0c_p\,u_b(T_f-T_0)
\quad\Rightarrow\quad
R_b\approx c_b\,\epsilon\,u_b\,\Theta,\qquad \epsilon=\frac{\rho_0c_p}{\rho_{s0}c_s},\quad \Theta=\frac{T_f-T_0}{T_{ig}-T_0},
\label{eq:Rb}
\end{equation}
where $c_b<1$ is the fraction of the gas heat that reaches the fuel ahead. The mass flux $\rho_0u_b$ is that of the incoming air, so thermal expansion does not enter Eq.~(\ref{eq:Rb}) directly. Rather it acts through the oxygen supply and the shape of the burning zone. With $\epsilon=0.043$, $u_b\approx0.26$~m/s at $U_\mathrm{ref}=1.5$~m/s, $\Theta\approx3.5$ and $c_b$ of order 0.5, $R_b\approx2$~cm/s. This is the in-bed mode.

The heat-capacity ratio $\epsilon$ sets the scale of $R_b$ because the front is a thermal wave in a porous solid. A volume of fuel bed needs $1/\epsilon\approx23$ times more heat to warm by a given amount than the same volume of gas carries, because although the needles fill only 3\% of the bed, their density is about 470 times that of air, and $\epsilon=\rho_0c_p/(\beta\rho_pc_s)$. The gas must therefore flow through many pore volumes of the bed before the fuel ahead reaches ignition, and the front advances at only a fraction $\epsilon$ of the gas speed, raised by the factor $\Theta$ because the gas arrives hotter than the ignition temperature. This is the thermal front of a fluid flowing through a porous solid, which travels at $\epsilon$ times the fluid velocity when gas and solid exchange heat quickly \citep{Schumann1929}. In the fire $c_b<1$ because part of the heat leaves the bed.


\paragraph{Depth of the flaming zone.} In a steady front the fuel crosses the flaming zone at the spread rate, so the depth of the zone is $D=R\,\tau_r$, where $\tau_r$ is the residence time, the time a piece of fuel keeps burning. This is a kinematic relation rather than a separate scaling, and $\tau_r$ is a burnout time like $\tau$ above. With $R$ from Eq.~(\ref{eq:Rb}),
\begin{equation}
D\approx c_b\,\epsilon\,\Theta\,u_b\,\tau_r ,
\label{eq:D}
\end{equation}
so the width of the combustion zone scales as the in-bed wind times the burnout time, with a small coefficient $c_b\epsilon\Theta\approx0.06$--0.08. The zone does not vanish without background wind, but now the fire-generated wind opposes the front motion, so Eq.~(\ref{eq:Rs}) applies, with diffusion acting against the air drawn through the bed by the plume, and radiation also preheats the fuel, so $R$ and $D$ stay finite. The burnout times behind $\tau$ and $\tau_r$ are empirical. Model version 1 (in-bed burning) imposes a burn time of 10~s taken from them, so with $R\approx1$--2~cm/s it is expected to give a rather wide combustion zone, at least 0.1--0.2~m; when oxygen limits the burning, the residence time and the zone are longer still (Section~\ref{sec:expansion}). A denser packing, or a lower porosity and permeability, would slow the wind in the unburned fuel and give a narrower frontal combustion zone; the denser packing also lowers $\epsilon$.

\paragraph{The two modes compared.} The ratio $\Pi=R_s/R_b$ measures the importance of surface heating. With the numbers above, $\Pi$ is of order 10 (between about 5 and 40) at $U_\mathrm{ref}=1.5$~m/s, hence wherever there is a flame over the bed, the surface mode should dominate. The two rates also depend differently on the wind and on the thermodynamics. $R_b$ grows in proportion to $u_b$, hence to $U$, while $R_s$ grows with $\sqrt K$, which for surface-layer eddies scales as $\sqrt{u_*z}\propto U^{1/2}$. In the bed, $R_b\propto1/(T_{ig}-T_0)$ while at the surface, $R_s\propto(T_p-T_0)^{-1/2}$, so the surface mode is less sensitive to the ignition temperature.

\subsection{Fluctuating heat release and acoustic streaming}

Fluctuations driven by small-scale turbulence in the background wind or by acoustics are under-represented in wildland models. A 10\% fluctuation in heat release at $R=1$~cm/s, if it went directly into the gas, would pump gas back and forth at about 0.4~m/s. Because the drag is quadratic, such an oscillation adds a mean resistance and could reduce the mean in-bed flow by roughly $u'^2/(4U_b^2)\approx20\%$.

Acoustic energy \citep{Lighthill1978} is generated over a wide range of frequencies by combustion and fluid instabilities \citep{MARCILLO2025110657}. We focus here on the higher combustion sources more localized to the bed for the purposes of inferring a role or not for these motions in the propagation of fire in the idealized bed. 
Even at higher fire frequencies (10--100~Hz), the sound wavelength in hot gas is 7--70~m, much larger than the bed, which is therefore acoustically compact. 

Pressure adjusts almost instantly across the bed, and the oscillating flow driven by unsteady heat release is the gas expanding and contracting, sloshing back and forth near the front. For illustration, take a strong source of an assumed 120~dB inside the bed (acoustic velocity amplitude 7--12~cm/s). The classical estimate for steady streaming around a cylinder, about $\tfrac32U_0^2/(\omega a)$ at the edge of the Stokes layer \citep{Stuart1966,Riley2001}, gives 1--3~cm/s around needles of radius 0.4~mm at 100~Hz. At lower frequencies, or in hot gas, the Stokes layer is thicker than the needle and the estimate no longer applies. Rayleigh streaming over the scale of the bed, of order $U_0^2/c$, is about $10^{-5}$~m/s.

Thus, while these estimates suggest a negligible role for acoustic streaming at the scale of the bed, at the scale of the needles the heat transfer may be modified significantly. In more densely packed beds the in-bed wind is much weaker, so the oscillating flow could be comparable to it, and the sound observed in a prescribed burn spans about 2--90~Hz \citep{MARCILLO2025110657}, mostly below the 100~Hz used above, where the displacements are larger and the estimate no longer applies. Our low-Mach-number model cannot simulate the acoustic effects themselves. Instead, we add a fluctuation to the heat source (case A2, Section~\ref{sec:A2}) to examine in idealized fashion the impact of high-frequency motions, and leave a wider range of frequencies and amplitudes for later work.

\subsection{The modeled mean flow}\label{sec:meanflow}

The model does not resolve eddies. Mixing is represented by prescribed eddy coefficients: $\nu_t$ of 0.005--0.016~m$^2$/s above the bed for the winds used (a log layer, $\kappa u_*(z-d)$), 0.01~m$^2$/s inside it, and, optionally, a flame-contact diffusivity of up to 0.1~m$^2$/s. With these values the model behaves as a laminar flow with large viscosity. The effective plume Reynolds number $\mathrm{Re}_\mathrm{eff}=F^{1/3}D/\nu_t$ is 15--80. A hot layer of thickness $\delta\approx3$~cm and temperature ratio $T/T_0\approx5$ lying under cold air has a Rayleigh number $g(\Delta T/T_0)\delta^3/(\nu_tK)\approx40$--300, below the onset of convection near $10^3$ in a layer at rest; in a shear flow, however, buoyancy and shear act together, which the next paragraph takes up.

The shear layers at the top of the bed and around a flame are, in principle, unstable to Kelvin--Helmholtz waves, the eddies that dominate mixing at the top of plant canopies \citep{Raupach1996}. Whether such waves can grow in the model is set by three numbers. The gradient Richardson number $\mathrm{Ri}=N^2/(\partial u/\partial z)^2$, with $N^2=(g/T_g)\,\partial T_g/\partial z$, compares buoyancy with shear -- a parallel shear flow is stable to small disturbances if $\mathrm{Ri}>1/4$ everywhere \citep{Miles1961,Howard1961}, and negative Ri, hot gas below cold, adds convective instability. The bulk value at the scale of the bed is about 3 (Table~\ref{tab:scales}). The second number is the thickness of the shear layer. A velocity jump of zero thickness, a vortex sheet, is unstable at all wavelengths, with growth increasing without limit as the waves shorten. A layer of finite vorticity thickness $\delta_\omega=\Delta U/(\partial u/\partial z)_\mathrm{max}$ is not, as waves much shorter than the layer do not feel the jump, so even without friction there is a fastest-growing wave, about $7\delta_\omega$ long and growing at about $0.19\,\Delta U/\delta_\omega$ for a hyperbolic-tangent profile \citep{Michalke1964}. The third is the shear-layer Reynolds number $\Delta U\delta_\omega/\nu_t$, which measures how strongly the eddy viscosity damps the waves. Damping, together with the drag inside the bed, removes the shortest waves first, so it lowers the peak growth rate and shifts the fastest-growing wave to longer wavelengths. With $\Delta U\approx1$~m/s, $\delta_\omega\approx0.1$~m and $\nu_t\approx0.005$~m$^2$/s the Reynolds number is about 20, so damping is significant but does not suppress the waves. Because the waves are carried along by the flow, the measure that matters is the number of e-foldings $\sigma L_s/c$ a disturbance can grow, where $\sigma$ is the growth rate, $c$ the speed at which the waves travel and $L_s$ the length of the shear layer. We compute $\sigma$ for the model's own mean profiles by solving the linear stability (Taylor--Goldstein) problem for two-dimensional waves with the eddy viscosity, an equal diffusivity of heat and the bed drag included (Appendix~\ref{app:stability}); the results are summarized in Section~\ref{sec:stability}.

Due to the coarse resolution and associated parameterizations the model cannot produce the buoyant lift-off and reattachment of a real flame, and the steady state it reaches is a model of the mean fire. Its eddy coefficients stand for the effect of the unresolved eddies and flame bursts. In a turbulent plume the eddy viscosity scales with the flow, $\nu_t\approx\alpha_ew\delta$ with entrainment coefficient $\alpha_e\approx0.1$ \citep{Morton1956}, so an eddy Reynolds number of order $1/\alpha_e=10$ is expected anyway. For $w\approx1.5$~m/s and $\delta\approx0.2$~m this gives $\nu_t\approx0.03$~m$^2$/s, close to the model's values above the bed. The model's limitation is that the coefficients are fixed and do not grow with fire intensity.

In this mean model the surface mode of Section~\ref{sec:turbscale} appears in two ways, first, through the prescribed flame-contact diffusivity, which stands in for flame bursts, and second, in the version with a flame, through the mean flame itself lying on the bed. Two things follow. The flame version needs no flame-contact diffusivity to produce a surface mode in the presence of background wind. Adding one in this situation partly counts flame contact twice. Also, no change of resolution within the practical range (1--2~cm) is likely to make the mean flame flicker, because the eddy coefficients and the numerical diffusion damp the instability and the flame sheet is too short for the surviving waves to grow far (Section~\ref{sec:stability}, Appendix~\ref{app:grid}). Flame diffusion and heat fluctuations are useful tools in this mean flow model to investigate the effects of unresolved processes.

\subsection{Anticipated results}\label{sec:anticipate}

The scaling leads us to expect the following, which Section~\ref{sec:results} tests:
\begin{enumerate}
\item \textbf{Basic behavior}. With in-bed burning, we expect a rate-of-spread $R=R_b$ of order 1--2~cm/s at $U_\mathrm{ref}=1.5$~m/s, growing roughly in proportion to the wind. With flaming, a change of regime near $N_C\approx1$: an upright plume that draws air in from ahead at low wind, a plume bent over the fuel at high wind, with the front angle increasing sharply between the two.
\item \textbf{Thermal expansion} affecting the spread rate only modestly, since the air mass flux, not the volume flux, carries heat in Eq.~(\ref{eq:Rb}), but changing the oxygen supply and hence where and how completely fuel burns.
\item \textbf{Flame diffusion.} With a flame over the bed, spread about an order of magnitude faster, set by the surface mode and growing as $\sqrt K$.
\end{enumerate}

\section{Model}\label{sec:model}

\subsection{Frame, geometry and wind}

\begin{figure}[t]
\centering
\figorbox{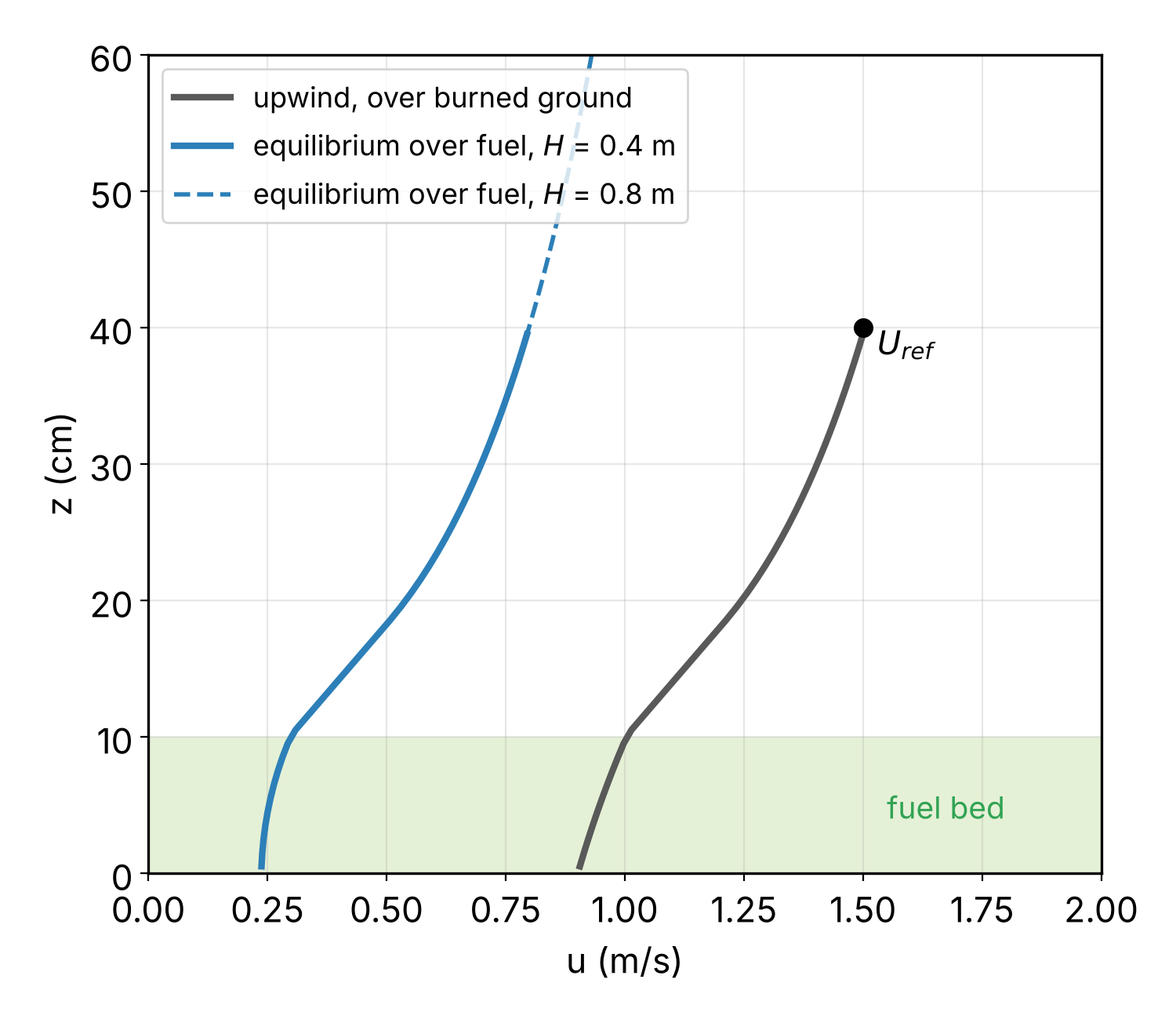}{0.55\textwidth}
\caption{Steady wind columns for $U_\mathrm{ref}=1.5$~m/s at $z_\mathrm{ref}=0.4$~m ($u_*=0.11$~m/s). Black: upwind profile over burned ground (the inflow before the fire reaches it; afterwards the inflow follows the partly burned fuel leaving the domain). Blue: equilibrium profile over unburned fuel with the same $u_*$, in a 0.4~m domain (solid) and a 0.8~m domain (dashed; identical below 0.4~m). The mean in-bed speed over fuel is 0.33 of the speed at 0.4~m over the fuel (0.26~m/s, or 0.17 of $U_\mathrm{ref}$), within the 0.2--0.35 range measured in pine-needle beds in a wind tunnel \citep{Bebieva2021}. Shading marks the fuel bed.}
\label{fig:wind}
\end{figure}

The domain is $0<x<L$, $0<z<H$ with the fuel bed in $0<z<h$, $h=0.1$~m; $x$ is downwind and $z$ upward. The frame moves with the front, the fuel bed and the ground slide upwind with velocity $-R\,\hat{\mathbf x}$, and $R$ is adjusted by a controller so that the leading edge of the front stays at a target position $x_t$. Wind is imposed as a constant stress $u_*^2$ at $z=H$. The inflow at $x=0$ is a steady one-dimensional wind column for that $u_*$. The value of $u_*$ is chosen so that the column over fully burned ground (5\% of the drag of fresh fuel) has the speed $U_\mathrm{ref}$ at the reference height $z_\mathrm{ref}=0.4$~m. In version 2.1 the inflow column is then recomputed every 0.25~s, with $u_*$ unchanged, for the drag of the fuel actually leaving the domain at $x=0$, row by row, and the inflow relaxes toward it over 20~s. The fire therefore receives its wind across the partly burned fuel it leaves behind, as a freely spreading fire does (Section~\ref{sec:free}). Before the fire reaches the inflow the column is that over burned ground. With this forcing, the near-bed wind does not depend on the height of the domain (Fig.~\ref{fig:wind}). Above the bed the eddy viscosity follows a log layer, $\nu_t=\max[\nu_h,\ \kappa u_*(z-d)]$ with displacement height $d=0.7h$. Inside the bed $\nu_t=\nu_\mathrm{bed}$. The ground has a quadratic wall friction rather than a no-slip condition, representing a thin frictional layer. The mean in-bed wind over fuel is $u_b\approx0.18\,U_\mathrm{ref}$ for $U_\mathrm{ref}=1.5$--5~m/s.

\begin{table}[t]
\centering
\caption{Model versions and cases.}
\label{tab:versions}
\small
\begin{tabular}{>{\raggedright\arraybackslash}p{3.3cm}>{\raggedright\arraybackslash}p{11.6cm}}
\toprule
Version 1 (in-bed burning) & The fuel burns inside the bed in a single capped reaction; half the heat is released in the bed. Spread is carried by hot gas moving through the bed (the in-bed mode). \\
Version 2.0 (flame) & The needles pyrolyze and the volatiles burn in a gas-phase diffusion flame inside or above the bed, plus char oxidation. The flame can heat the bed from above (the surface mode). \\
Version 2.1 (adjusted inflow) & Either chemistry, with the inflow wind computed for the partly burned fuel leaving the domain. All the results with in-bed burning, and the reference flame runs use this version. \\
\midrule
A1 & Full thermal expansion (low-Mach equations); the reference case. \\
A0 & Boussinesq: the gas keeps its cold density, so there is no expansion flow and no drop in heat capacity. \\
A0c & Boussinesq flow with the real heat capacity of hot gas: separates the heat-capacity change from the expansion flow. \\
A2 & A1 with the in-bed heat release fluctuating by 10\% at 10~Hz. \\
Free fire & No controller: the fire spreads across a 3~m domain in the ground frame. \\
\bottomrule
\end{tabular}
\end{table}

\subsection{Equations common to both versions}

The unknowns are the solid densities (per unit bed volume), the solid and gas temperatures $T_s$ and $T_g$, the oxygen mass fraction $Y$, the gas velocity $\vu=(u,w)$ (superficial velocity), the pressure $p$, and the incident radiation $G$; the flame version adds the volatile mass fraction $Y_v$. The porosity $\phi=1-\beta=0.97$ is close to one and is set to one in the gas equations.

\paragraph{Energy.} The solid and the gas exchange heat with a volumetric coefficient $H_v=h_c\,\sigma\rho_s/\rho_p$, where $h_c$ follows the Hilpert correlation for cylinders in crossflow \citep{Hilpert1933}:
\begin{align}
C_s\left(\frac{\partial T_s}{\partial t}-R\frac{\partial T_s}{\partial x}\right)&=q_s+\kappa_s\left[G-E(T_s)\right]+H_v(T_g-T_s),\\
\rho c_p\frac{DT_g}{Dt}&=\nabla\cdot(\rho c_p\mathsf K\nabla T_g)+q_g+\kappa_g\left[G-E(T_g)\right]+H_v(T_s-T_g)+\dot m\,c_p(T_s-T_g),
\end{align}
where $C_s$ is the heat capacity of the solid per unit volume, $q_s$ and $q_g$ are the chemical heat sources in the solid and gas, and $\dot m$ is the rate at which the solid produces gas. There is no conduction in the solid; heat reaches unburned fuel through the gas, by advection and mixing, and by radiation.

\paragraph{Mass and density: cases A0, A0c, A1.}
\begin{align}
\text{A1 (and A2):}&\quad \rho=\frac{P_0}{R_gT_g},\qquad \nabla\cdot\vu=\frac{1}{T_g}\left(\frac{DT_g}{Dt}\right)_\text{non-advective}+\frac{\dot m}{\rho},\\
\text{A0:}&\quad \rho=\rho_0,\qquad \nabla\cdot\vu=0,\\
\text{A0c:}&\quad \rho=\rho_0 \text{ (flow, mass, species)},\quad \rho_E=\frac{P_0}{R_gT_g}\text{ (gas heat capacity)},\qquad \nabla\cdot\vu=0.
\end{align}
Case A1 is the low-Mach model with full thermal expansion. Case A0 is Boussinesq, the gas keeps its cold density everywhere, which removes both the expansion flow and the drop in the gas heat capacity per unit volume as it heats. Case A0c keeps the Boussinesq flow, mass and species transport, so mass is conserved, but uses the real heat capacity $\rho_Ec_p$ of hot gas in the gas energy equation and the gas--solid exchange. The sequence A0 $\to$ A0c $\to$ A1 therefore adds first the heat-capacity change and then the expansion flow. (A variant with the real density everywhere but $\nabla\cdot\vu=0$ was rejected because it does not conserve gas mass through the hot zone.)

\paragraph{Momentum.} The gas momentum equation includes drag from the fuel on the velocity relative to the fuel, $\vu_f=-R\hat{\mathbf x}$, and buoyancy:
\begin{equation}
\frac{D\vu}{Dt}=-\frac{\nabla p}{\rho}+\nabla\cdot(\nu_t\nabla\vu)-\mathcal D\,(\vu-\vu_f)+g\left(\frac{T_g}{T_0}-1\right)\hat{\mathbf z},\qquad
\mathcal D=s\left[r_\mathrm{lin}\left(\frac{T_g}{T_0}\right)^{1.7}+c_q\,|\vu-\vu_f|\right],
\end{equation}
where $s$ falls from 1 in unburned fuel to 0.05 in fully burned fuel. The linear term is the pore-scale (Darcy) drag, which grows with the molecular viscosity of hot gas; the quadratic term is the form drag. The drag coefficients are effective values calibrated so that the wind column over fuel has a mean in-bed speed of about one third of the wind at 0.4~m, as in the wind-tunnel profiles of \citet{Bebieva2021}. Drag estimated from needle geometry alone gave in-bed winds of only 2--3\% of the wind above. The calibrated drag is weak enough that the flow in the bed can reverse downstream of the front, where the plume entrains air back toward the fire through the unburned fuel (Section~\ref{sec:sweep}). With a higher packing the larger drag would confine this entrainment flow to a thin layer close to the front.

\paragraph{Radiation.} In the P1 approximation \citep{Modest2013},
\begin{equation}
-\nabla\cdot\left(\frac{1}{3\kappa}\nabla G\right)+\kappa G=\kappa_sE(T_s)+\kappa_gE(T_g)+\chi_r q_{fl},\qquad \kappa=\kappa_s+\kappa_g,\quad \kappa_s=\frac{\sigma\rho_s}{4\rho_p},
\end{equation}
with black (Marshak) boundaries at the ambient temperature. The emission $E(T)$ is linearized along the chord through $T_0$ and $T_r=1000$~K, $E=4\sigma_{SB}[T_0^4+(T_r^4-T_0^4)(T-T_0)/(T_r-T_0)]$, which is exact at both ends and matches the linear radiation term of \citet{Bebieva2020}. The gas absorption $\kappa_g=1$~m$^{-1}$ stands for smoke. In the flame version a fraction $\chi_r$ of the flame heat release $q_{fl}$ is emitted into the radiation field, and the solid emits $\max[E(T_s),4\sigma_{SB}T_s^4]$, because the chord underestimates emission well above $T_r$ (twelvefold at 2500~K) and glowing char could otherwise not cool by radiation.

\paragraph{Mixing.} Heat and species are mixed by a background eddy diffusivity $\nu_t/\mathrm{Pr}_t$ plus an optional anisotropic flame-contact diffusivity that switches on in hot gas,
\begin{equation}
K_x=\frac{\nu_t}{\mathrm{Pr}_t}+K^{fl}_x\,w_{fl}\,\phi(T_g),\qquad K_z=\frac{\nu_t}{\mathrm{Pr}_t}+K^{fl}_z\,w_{fl}\,\phi(T_g),
\end{equation}
where $\phi$ ramps from 0 at 400~K to 1 at 1200~K and $w_{fl}=0.3$ inside the bed and 1 above it. $K^{fl}_x=0.1$~m$^2$/s follows the flame flicker estimate $fl^2$ with $f\approx10$~Hz and $l\approx0.1$~m \citep{Bebieva2020,Tang2017}; $K^{fl}_z=0.02$~m$^2$/s.

\subsection{In-bed burning (version 1)}

Fuel is carried upwind by the sliding bed and consumed by a single reaction that leaves a char residue $\rho_c=\nu_c\rho_{s0}$:
\begin{equation}
\frac{\partial\rho_s}{\partial t}-R\frac{\partial\rho_s}{\partial x}=-\omega,\qquad
\omega=(\rho_s-\rho_c)\,k(T_s)\,\mathcal H(T_s-T_{ig})\,\frac{Y}{Y_\infty},\qquad
k=\min\left\{k_\mathrm{ref}e^{-\frac{E}{\mathcal R}\left(\frac{1}{T_s}-\frac{1}{T_\mathrm{ref}}\right)},\ \frac{1}{b}\right\}.
\end{equation}
The ignition temperature $T_{ig}$ switches the reaction on, the Arrhenius factor sets the rate as the fuel heats, and the rate is capped at $1/b$, where $b=10$~s is the burn time used by \citet{Bebieva2020}, representative of the burnout times measured in prescribed fires \citep{Currie2019}. In each time step a cell cannot burn more fuel than its oxygen allows. A fraction $\chi=0.5$ of the heat of combustion is released in the bed, and a fraction $f_s=0.5$ of that goes to the solid: $q_s=f_s\chi\Delta H\omega$, $q_g=(1-f_s)\chi\Delta H\omega$, $\dot m=\omega$, $C_s=\rho_sc_s$. Oxygen obeys
\begin{equation}
\rho\frac{DY}{Dt}=\nabla\cdot(\rho\mathsf K\nabla Y)-s_O\,\omega-\dot m Y,\qquad s_O=1.18.
\end{equation}
The remaining half of the heat stands for the flame above the bed, which this version does not have. In case A2 the in-bed heat release is multiplied by $1+\epsilon_f\,\xi(t)$, with $\xi=\sin(2\pi f t)$, $\epsilon_f=0.1$ and $f=10$~Hz, uniform in phase over the bed.

\subsection{Pyrolysis and a gas-phase flame (version 2.0)}\label{sec:pyro}

The solid is dry fuel $\rho_f$, char $\rho_c$, water $\rho_w$ and an inert residue $\rho_a=0.02\rho_{s0}$, so $C_s=(\rho_f+\rho_c+\rho_a)c_s+\rho_wc_w$. Burning is split into three steps.

\paragraph{Pyrolysis.} Heated fuel releases volatiles and leaves char, without oxygen:
\begin{equation}
\omega_p=k_p(T_s)\,\rho_f,\qquad k_p=k_{p,\mathrm{ref}}\exp\!\left[-\frac{E_p}{\mathcal R}\left(\frac{1}{T_s}-\frac{1}{T_{p,\mathrm{ref}}}\right)\right],
\end{equation}
with $E_p=125$~kJ/mol and $k_{p,\mathrm{ref}}=1$~s$^{-1}$ at 650~K, so pyrolysis is slow below 600~K and fast above 700~K. A fraction $Y_c=0.2$ becomes char and $1-Y_c$ volatiles, and pyrolysis absorbs $\Delta H_p=0.4$~MJ/kg.

\paragraph{Diffusion flame.} Volatiles and air reach the flame from separate sides, as in a diffusion flame \citep{BurkeSchumann1928}. In each time step all volatiles and oxygen that meet in a cell react, $\Delta Y_v=\min(Y_v,Y/s_v)$, wherever the gas is hotter than an ignition threshold $T_{gi}$ (a linear ramp over 750--850~K, close to the autoignition temperature of carbon monoxide, the main flammable product). The burning rate is therefore set by how fast the eddy diffusion brings fuel and air together. A finite mixing time $\tau_\mathrm{mix}$ \citep{Magnussen1977} is tested as an option. The heat of combustion of the volatiles is $\Delta H_v=14$~MJ/kg, with $s_v=1.07$, which corresponds to 13.1~MJ per kg of oxygen \citep{Huggett1980}. The flame heat goes into the gas, $q_g=(1-\chi_r)q_{fl}$, with $\chi_r=0.3$ radiated.

\paragraph{Char oxidation.} Char burns with oxygen at the needle surface, at a kinetic rate $k_c(T_s)\rho_cY/Y_\infty$ ($k_c=0.01$~s$^{-1}$ at 800~K, $E_c/\mathcal R=9000$~K) in series with the rate at which oxygen reaches the surface, $H_vY/(c_ps_c)$ by the heat--mass analogy; $\Delta H_c=32$~MJ/kg and $s_c=2.67$. Half of the char heat goes to the solid and half to the gas, standing for CO that burns close to the needle.

\paragraph{Species.} The volatiles and oxygen obey
\begin{equation}
\rho\frac{DY_v}{Dt}=\nabla\cdot(\rho\mathsf K\nabla Y_v)+(1-Y_c)\omega_p-\omega_g-\dot mY_v,\qquad
\rho\frac{DY}{Dt}=\nabla\cdot(\rho\mathsf K\nabla Y)-s_v\omega_g-s_c\omega_c-\dot mY,
\end{equation}
with $\dot m=(1-Y_c)\omega_p+\omega_c+\omega_w$ (the last term drops out in cases A0 and A0c, whose continuity has no mass source). Fuel moisture, evaporating at 373~K with the heat available above that temperature, is an option; the runs here are dry. The burn time $b$, the ignition switch and the fractions $\chi$ and $f_s$ of version 1 (in-bed burning) are not used; $T_{ig}=550$~K only defines the leading edge for the diagnostics.

\paragraph{Ignition.} A strip of the bed is heated toward 1000~K for $t_\mathrm{hold}=3$--6~s, and during that time the flame may burn at any temperature over the strip and up to 0.2~m above it (a pilot). Without the pilot the strip pyrolyzes before its gas is hot enough, and the volatiles blow away unburned.

\subsection{Control and diagnostics}

After 15~s with in-bed burning or 8~s with a flame the bed speed follows
\begin{equation}
\frac{dR}{dt}=\frac{\bar x_l-x_t}{\tau_c^2}+\frac{2v_f}{\tau_c},
\end{equation}
where $\bar x_l$ is the mean leading-edge position, $v_f$ its filtered velocity and $\tau_c=5$~s, a critically damped response.

The target $x_t=\max(0.35~\mathrm m,\ x_\mathrm{up}+D)$ moves with the flaming depth $D$ so that the burnout front stays at least $x_\mathrm{up}=0.2$~m from the inflow. The diagnostics are the leading edge $x_l(z)$, the most downwind position where $T_s>T_{ig}$ in each row of the bed, the burnout front $x_b(z)=\int B\,dx$, where $B$ is the burned fraction, the angles $\theta_l$ and $\theta_b$ of straight-line fits to $x_l(z)$ and $x_b(z)$, measured from vertical and positive when the top of the front is ahead, the flaming depth $D=\overline{x_l-x_b}$, the heat release per unit length $Q$, $F$, $N_C$ and $\mathrm{Re}_\mathrm{eff}$ from Section~\ref{sec:scaling}. Results are averaged over the last 30--40~s of each run, as stated with each table. Table~\ref{tab:versions} lists the versions and cases, and Table~\ref{tab:params} the parameters.

\begin{table}[t]
\centering
\caption{Default parameters.}
\label{tab:params}
\small
\begin{tabular}{p{4.6cm}p{6.4cm}p{3.9cm}}
\toprule
Parameter & Value & Note \\
\midrule
Bed depth $h$, domain $L\times H$ & 0.1 m; 2 m $\times$ 0.4 m (in-bed), 2 m $\times$ 0.8 m (flame) & \\
Grid & 1 cm (in-bed), 2 cm (flame) & 1-2 cm tested: in-bed $R$ +17\%, flame within 4\% \\
Packing $\beta$, $\sigma$, $\rho_p$, $c_s$ & 0.03, 5000 m$^{-1}$, 550 kg m$^{-3}$, 1800 J kg$^{-1}$K$^{-1}$ & pine needles \\
$U_\mathrm{ref}$, $z_\mathrm{ref}$, $u_*$ & 1.5 m/s, 0.4 m, 0.11 m/s & \\
$\nu_\mathrm{bed}$, $\nu_h$, $d/h$ & 0.01, 0.005 m$^2$/s, 0.7 & in-bed $K$ $10^{-3}$--$10^{-2}$ \\
$r_\mathrm{lin}$, $c_q$, $C_g$ & 0.3 s$^{-1}$, 0.6 m$^{-1}$, 0.01 & calibrated \\
$K^{fl}_x$, $K^{fl}_z$, $w_{fl}$ in bed & 0.1, 0.02 m$^2$/s, 0.3 & flame flicker \\
$T_r$, $\kappa_g$ & 1000 K, 1 m$^{-1}$ & linearized radiation \\
\multicolumn{3}{l}{\emph{Version 1 chemistry (in-bed burning)}} \\
$T_{ig}$, $k_\mathrm{ref}$, $T_\mathrm{ref}$, $E/\mathcal R$ & 550 K, 0.1 s$^{-1}$, 650 K, $10^4$ K & rate cap near 650 K \\
Burn time $b$, char fraction $\nu_c$ & 10 s, 0.2 & \\
$\Delta H$, $\chi$, $f_s$, $s_O$ & 17 MJ kg$^{-1}$, 0.5, 0.5, 1.18 & cellulose \\
\multicolumn{3}{l}{\emph{Version 2.0 chemistry (pyrolysis and flame)}} \\
$k_{p,\mathrm{ref}}$, $T_{p,\mathrm{ref}}$, $E_p$, $\Delta H_p$, $Y_c$ & 1 s$^{-1}$, 650 K, 125 kJ/mol, 0.4 MJ/kg, 0.2 & \\
$\Delta H_v$, $s_v$, $T_{gi}$, $\chi_r$ & 14 MJ/kg, 1.07, 800 K, 0.3 & fast chemistry \\
$k_c$, $E_c/\mathcal R$, $\Delta H_c$, $s_c$ & 0.01 s$^{-1}$ at 800 K, 9000 K, 32 MJ/kg, 2.67 & diffusion-limited \\
\bottomrule
\end{tabular}
\end{table}

\section{Numerics}\label{sec:numerics}

The equations are discretized on a staggered (MAC) grid. Advection of scalars and momentum uses a MUSCL scheme with the van Leer limiter \citep{vanLeer1979}, advanced with a two-stage strong-stability-preserving Runge--Kutta step. Diffusion, drag and gas--solid exchange are implicit, and the solid reactions are integrated exactly over each step as exponential decays. The velocity is projected \citep{Chorin1968} with a variable coefficient $\Delta t/[\rho(1+\Delta t\,\mathcal D)]$ that includes the drag, so the pressure equation is consistent with the implicit drag. The divergence matches the low-Mach source to about $10^{-9}$~s$^{-1}$. Sparse systems are solved with preconditioned conjugate gradients (incomplete Cholesky), with a direct solve as a fallback. The P1 radiation equation is solved every five steps. The time step is limited by an advective Courant number of 0.4 and by 2~ms. Pressure is zero at the outflow (downstream end and top); air drawn in through those boundaries enters at ambient temperature and oxygen. A run can be restarted from the state of a previous run on the same grid, which is how the wind sweep was made.

\paragraph{Cost and resolution.} An 80~s run with in-bed burning (version 1 chemistry) in a 2~m $\times$ 0.4~m domain on the 1~cm grid takes about 15--20 minutes on a laptop. A run with a flame (version 2.0 chemistry) in a 2~m $\times$ 0.8~m domain on a 2~cm grid takes about the same, because the flame raises velocities to 5--8~m/s and shortens the time step. Higher resolution was tested, and the 1~cm and 2~cm grids give spread rates and angles within 4\% and $1^\circ$ of each other, while with in-bed burning the 2~cm grid spreads 17\% faster, with a leading edge 3$^\circ$ and a burnout front 8$^\circ$ more tilted (Appendix~\ref{app:grid}). Resolving flame puffing would need grids of a few millimeters and molecular-scale diffusivities
Two ways of reducing the computation time were considered. Lagrangian (semi-Lagrangian) advection would remove the Courant limit on the time step, but most of the cost per step is in the implicit solves for pressure, diffusion and radiation, and the heat release and gas--solid exchange themselves need time steps of a few milliseconds, so the gain would be perhaps a factor of two. Nesting is promising but was not pursued here owing to the range of potential behaviors crossing nest boundaries.

\paragraph{Verification.} With uniform drag and no fire, the two-dimensional flow reproduces the one-dimensional wind column to $10^{-13}$~m/s, and with stress forcing the near-bed wind changes by less than 0.5\% when the domain height is doubled. An independent python re-implementation of the solver reproduces the MATLAB results to four or five significant figures (Appendix~\ref{app:verify}) and was used to test each change. The model is capable of simulating fires with no background wind, including backing fire, though these cases are not pursued here.

\section{Results}\label{sec:results}

\begin{figure}[p]
\centering
\figorbox{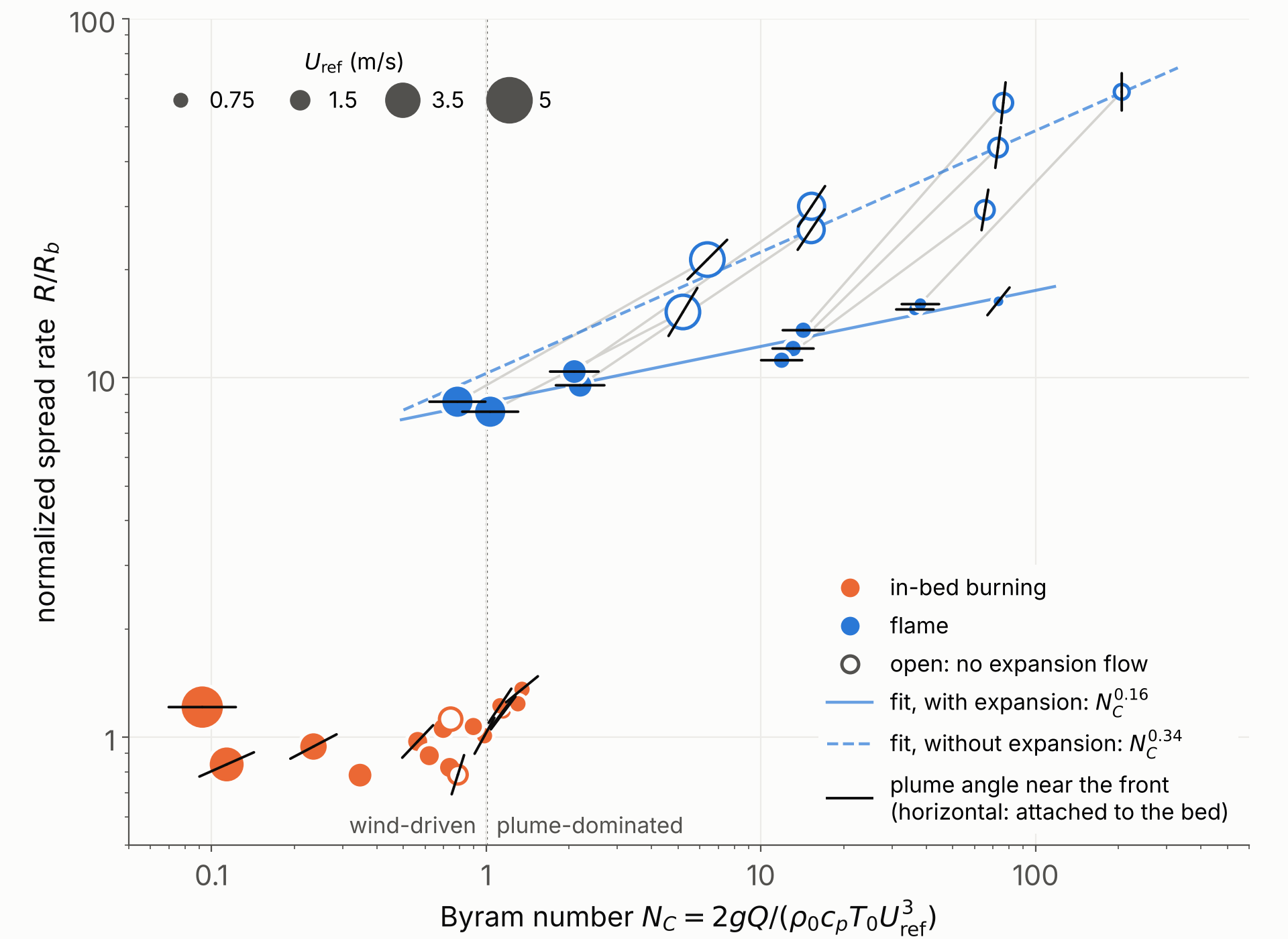}{0.9\textwidth}
\caption{Overview of the runs with the version 2.1 (corrected) inflow. The spread rate $R$ is normalized by the in-bed scaling $R_b=0.8\,\epsilon\,u_b$ (Eq.~\ref{eq:Rb}), with $\epsilon=\rho_0c_p/\rho_{s0}c_s$ and $u_b$ the in-bed wind over fresh fuel for each wind and packing, and plotted against the Byram number $N_C=2gQ/(\rho_0c_pT_0U_\mathrm{ref}^3)$ (Eq.~\ref{eq:NC}), with $Q$ the heat released in the domain. Orange: in-bed burning (version 1 chemistry, default flame-contact diffusivity), comprising controlled runs at 1.5--5~m/s (1~cm grid), controlled runs on the 2~cm grid and in the 0.8~m-high domain, and free fires at 1.5--2.5~m/s. Blue: flame chemistry (version 2.0, no flame-contact diffusivity) at 0.75--3.5~m/s and fuel loads of 1.1--2.5~kg~m$^{-2}$ (2~cm grid, 2~m $\times$ 0.8~m domain). Filled symbols have full thermal expansion (A1). Open symbols have no expansion flow. A0c for in-bed burning (the A0 in-bed fire went out) and A0 for the flame, shown where those runs settled (Table~\ref{tab:brake}). Grey lines join flame runs with the same wind and load, and symbol size increases with $U_\mathrm{ref}$. Lines are power-law fits to the flame runs with expansion (solid, $R/R_b\propto N_C^{0.16}$) and without (dashed, $N_C^{0.34}$). The dashed fit is extended below its data to $N_C=0.5$, for comparison at equal $N_C$. The dotted line, $N_C=1$, nominally separates wind-driven from plume-dominated fires. The line through each marker shows the angle of the plume near the front. It is horizontal  where the core of the plume (the hottest gas in each column) stays within 0.1~m of the top of the bed for at least 0.25~m downstream of the leading edge (adapted from \citet{Verma2022}).
}
\label{fig:regimes}
\end{figure}

\begin{figure}[p]
\centering
\figorbox{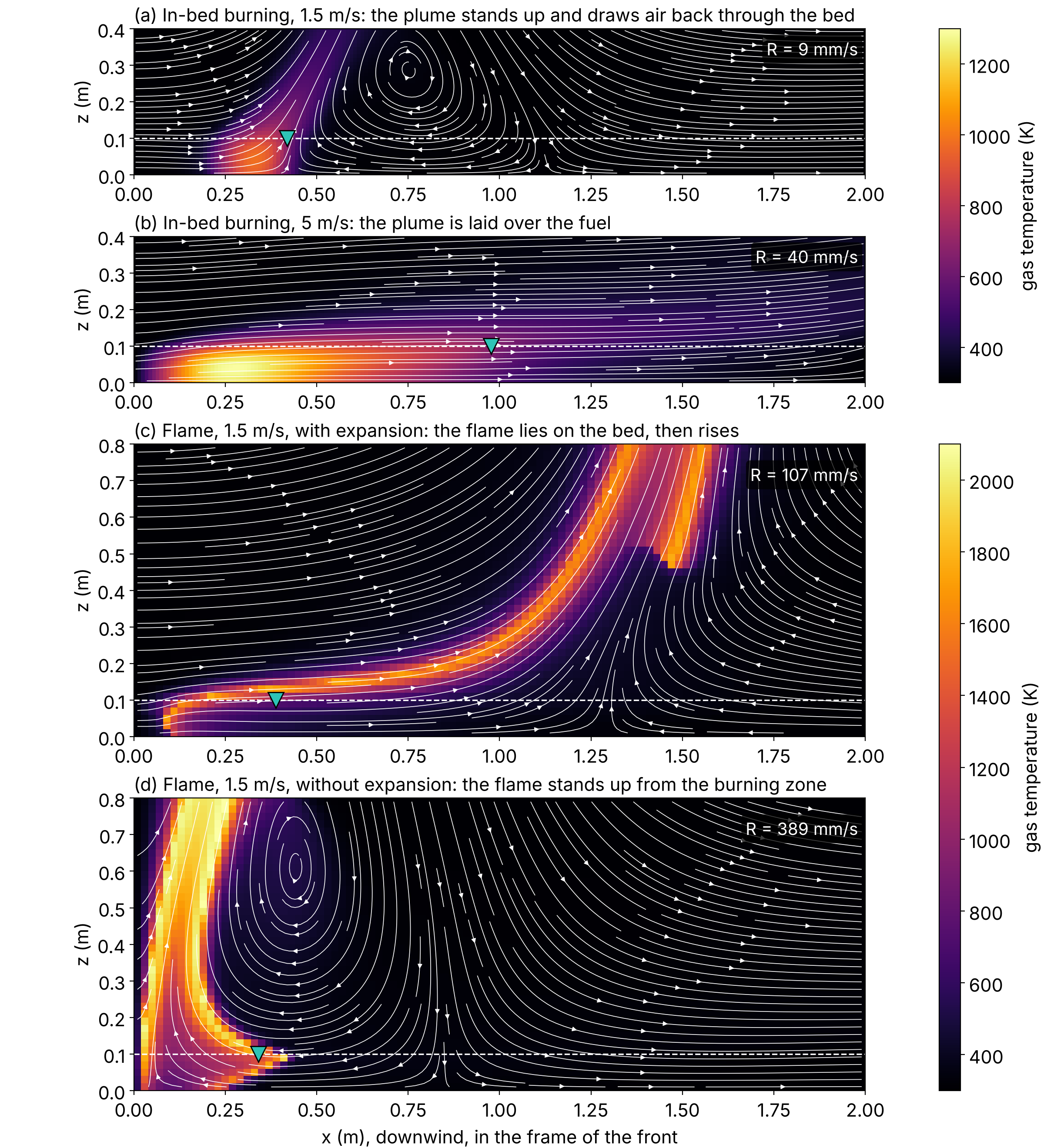}{0.95\textwidth}
\caption{Four of the fires of Fig.~\ref{fig:regimes}: time-averaged gas temperature with streamlines of the mean flow in the frame of the front (version 2.1 inflow). (a) In-bed burning at 1.5~m/s (1~cm grid, 0.4~m domain). The plume stands up, and air flows back toward the fire through the bed ahead of it. (b) In-bed burning at 5~m/s, where the plume is laid over the fuel and the flow is downwind everywhere. (c) The flame chemistry at 1.5~m/s with full expansion ($K^{fl}=0$, 2~cm grid, 0.8~m domain). The flame lies on the bed for about a meter before it rises. (d) As (c) but without the expansion flow (case A0, continued run), where the flame stands up from the burning zone and the fire spreads 3.6 times faster. Triangles mark the leading edge, dashed lines the top of the bed, and the spread rate $R$ is given in each panel. The temperature scale differs between the in-bed (a, b) and flame (c, d) panels.}
\label{fig:examples}
\end{figure}

Figure~\ref{fig:regimes} gathers the runs of this section as a guide to what follows. To illustrate the fire regimes, spread rates are scaled by the in-bed rate $R_b$ of Eq.~(\ref{eq:Rb}) and plotted against the Byram number. Two modes of spread stand out, about a factor of ten apart over more than two decades of $N_C$. With in-bed burning (version 1 chemistry) the fire spreads close to $R_b$ whether it is held in place by the controller or spreads freely, and whether it is wind-driven or plume-dominated (Sections~\ref{sec:expansion}--\ref{sec:free}). With a flame (version 2.0 chemistry) it spreads 8--16 times faster than $R_b$ (Section~\ref{sec:flame}). Thermal expansion slows the flame fires. Without the expansion-driven flow they spread 1.9--4.3 times faster still and release five to eight times as much heat, which moves them to higher $N_C$ along the grey lines (Sections~\ref{sec:thermo} and \ref{sec:brake}). With expansion, the flame spread rate depends only weakly on $N_C$. The brake is weakest in the strongest wind, 3.5~m/s, where the flame fires are wind-driven or close to it ($N_C\approx0.8$--1), but even there it slows them about two- to two-and-a-half-fold. The two modes also overlap in $N_C$. Near $N_C\approx1$ there are both in-bed and flame fires, as the mode of spread is set by whether the fuel burns with a flame, not by the Byram number. The lines through the markers show how the plume leaves the bed. With a flame and full expansion, at winds of 1--3.5~m/s, the flame lies on the bed near the front even where $N_C$ is up to about 40, and rises only 0.3--1~m downstream; at 0.75~m/s it lies on the bed for only about 0.2~m. Without expansion the flame stands up from the burning zone at 1--1.5~m/s and leans at 45--60$^\circ$ at 2.5--3.5~m/s. With in-bed burning the plume rises at 25--70$^\circ$ up to 4~m/s and is laid over only at 5~m/s.  Figure~\ref{fig:examples} shows four of these fires, from the two extremes of each mode.

\subsection{Thermal expansion with in-bed burning}\label{sec:expansion}

\begin{figure}[p]
\centering
\figorbox{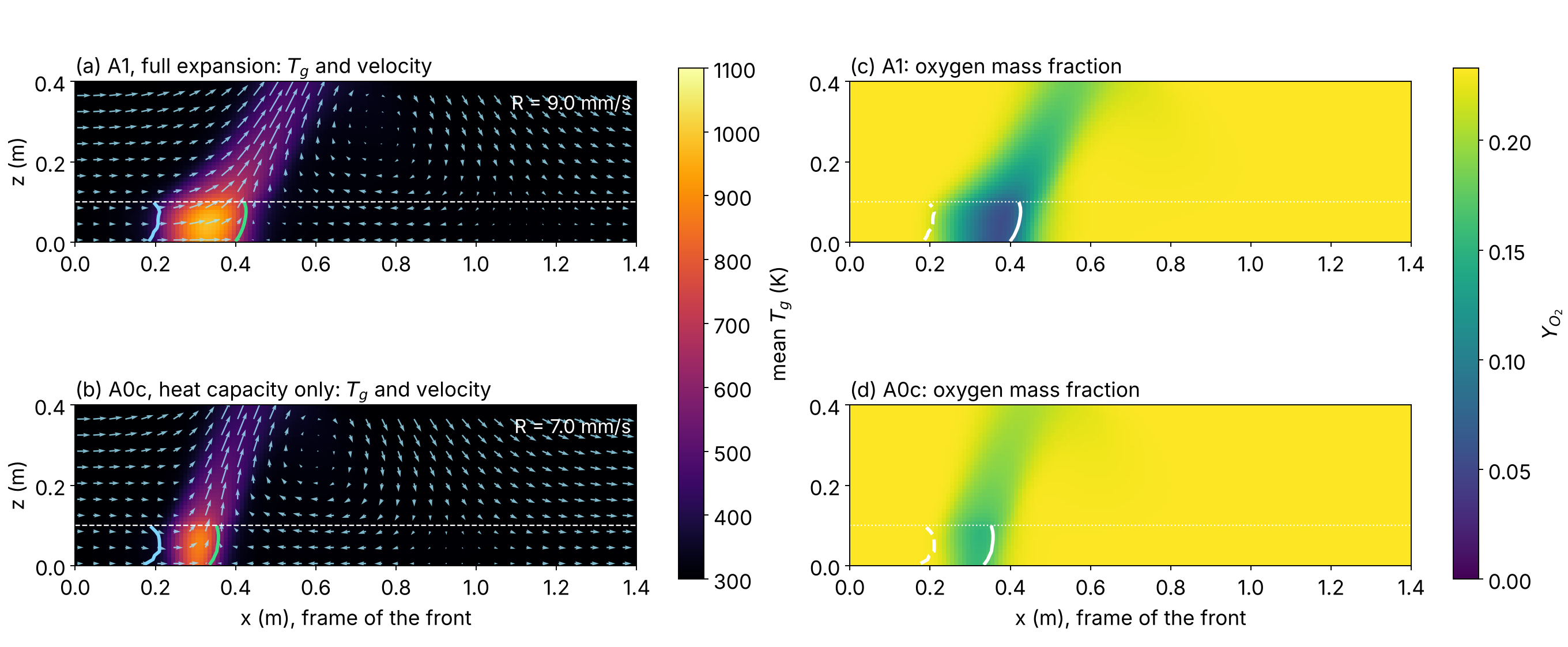}{\textwidth}
\caption{Time-averaged gas temperature with velocity in the frame of the front (left) and oxygen mass fraction (right) for cases A1 (full expansion) and A0c (heat capacity only) with in-bed burning at $U_\mathrm{ref}=1.5$~m/s (version 2.1 inflow, 1~cm grid). Green and light-blue lines (left) and solid and dashed white lines (right) mark the leading edge and the burnout front; the dashed or dotted line is the top of the bed. The Boussinesq case A0 went out and is not shown.}
\label{fig:fields}
\end{figure}

\begin{figure}[t]
\centering
\figorbox{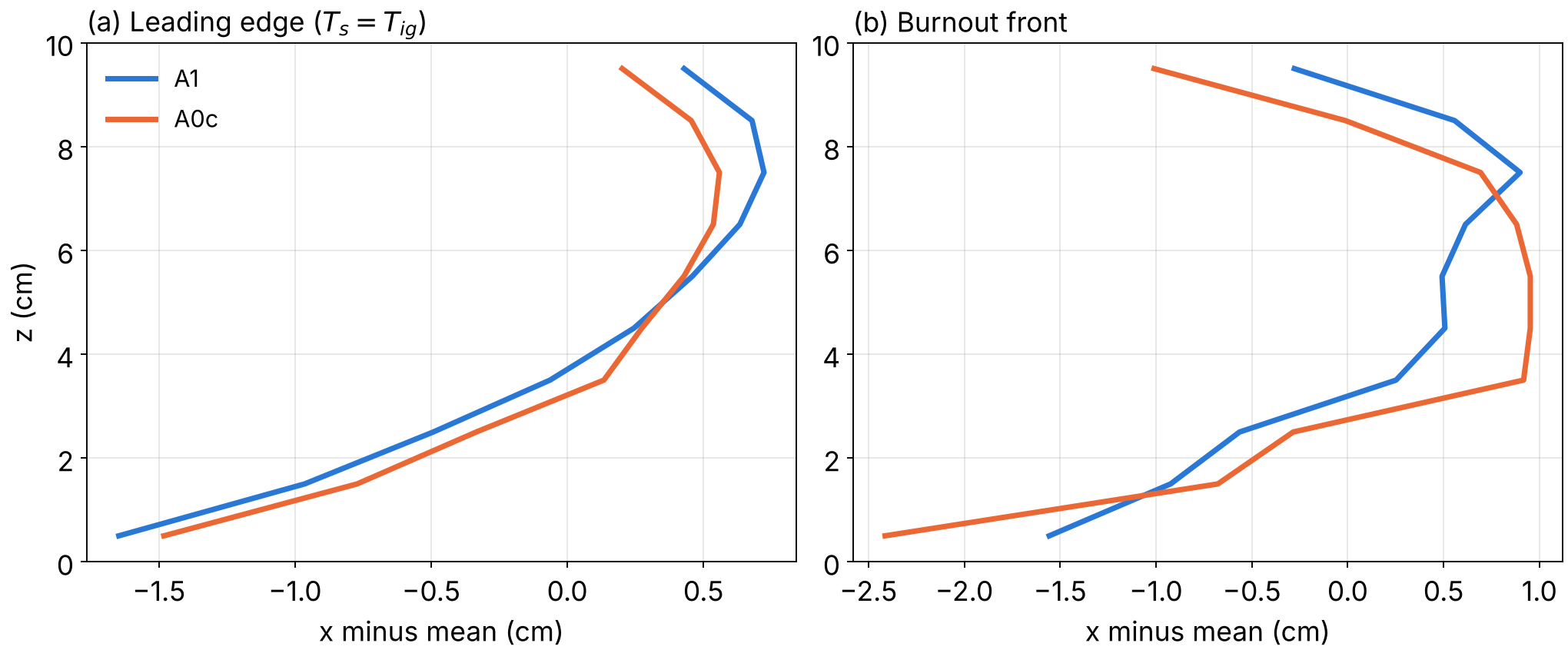}{0.9\textwidth}
\caption{Time-averaged shapes of the leading edge (a) and the burnout front (b) for A1 and A0c with in-bed burning, each relative to its mean position.}
\label{fig:fronts}
\end{figure}

Table~\ref{tab:expansion} compares the expansion cases with in-bed burning (version 1 chemistry, version 2.1 inflow) at $U_\mathrm{ref}=1.5$~m/s; Fig.~\ref{fig:fields} shows the averaged fields and Fig.~\ref{fig:fronts} the front shapes. In A1 the front spreads at 9.0~mm/s, the leading edge is nearly straight and tilted 13$^\circ$ with its top ahead, and the burnout front 10$^\circ$. The flaming zone is 0.22~m deep, so fuel spends $D/R\approx24$~s in it, more than twice the imposed burn time. The oxygen supply stretches the burning. Oxygen falls to 0.06 in the bed. The Byram number is 1.0 (in-bed heat release) and $\mathrm{Re}_\mathrm{eff}\approx23$. The plume stands up, and air flows back toward the fire through the bed from about 0.05 to 0.7~m ahead of the leading edge (Fig.~\ref{fig:fields}a).

Burning behind the front is incomplete. Fuel leaving through the upstream boundary is 65\% burned on average (62\% in the bottom row and 61\% in the top), and the heat release of 65~kW/m is consistently about two-thirds of the 100~kW/m that complete burning at 9.0~mm/s would release in the bed. The wind reaching the fire through the bed has crossed this partly burned fuel, and its mean in-bed speed at the inflow is 0.47~m/s.

The Boussinesq fire (A0), whose hot gas keeps the heat capacity of cold air, did not survive. It spread at first, but faded as the inflow wind weakened toward that over partly burned fuel and went out after 123~s, its solid peaking at only 780--840~K in the last minute. A freely spreading A0 fire (Python implementation, Section~\ref{sec:free}) went out after 29~s. Because the hot gas holds as much heat per unit volume as cold air, the same heat release warms it less, and at the in-bed wind a free fire receives the burning cannot keep itself going. With the real heat capacity of hot gas but no expansion flow (A0c), the fire spreads steadily, at 7.0~mm/s. The drop in the heat capacity of the gas as it heats is what keeps the in-bed fire alive at this wind.

Adding the expansion flow (A0c $\to$ A1) speeds spread by 28\%, tilts both fronts by about 3$^\circ$, deepens the flaming zone by 44\%, raises the peak gas temperature by 100~K and draws the oxygen in the bed down from 0.15 to 0.06. Two effects of expansion act together. Gas leaving the burning zone faster than it enters is pushed forward through the bed against the plume's indraft. At the leading edge the in-bed gas still moves forward at 0.20~m/s in A1 but has stopped in A0c, the point where the forward flow meets the indraft lies 2--3~cm further ahead, and the gas 2~cm ahead of the leading edge is 40~K hotter. This preheats the fuel ahead and speeds spread. At the same time the expansion flow pushes incoming air up and over the burning zone, so less oxygen reaches it and the burning lasts longer, which deepens the zone. With in-bed burning, expansion therefore speeds the front modestly, through the forward push of hot gas, while it reduces the oxygen in the burning zone.

\begin{table}[t]
\centering
\caption{Thermal-expansion cases with in-bed burning at $U_\mathrm{ref}=1.5$~m/s (version 1 chemistry with the version 2.1 inflow; 2~m $\times$ 0.4~m domain, 1~cm grid, averages over the last 40~s of 200~s runs). Angles are from vertical, positive when the top of the front is ahead. Peak $T_g$ and minimum $Y$ are taken from the time-averaged fields; $Q$ is the in-bed heat release. The burned fraction is that of the fuel leaving through the upstream boundary, and $u_\mathrm{in}$ the mean in-bed speed of the inflow wind. The Boussinesq fire (A0) went out.}
\label{tab:expansion}
\begin{tabular}{lccc}
\toprule
 & A1 & A0c & A0 \\
 & expansion & heat capacity only & Boussinesq \\
\midrule
$R$ (mm/s) & 9.0 & 7.0 & went out at 123 s \\
$\theta_l$, $\theta_b$ & 13.2$^\circ$, 10.4$^\circ$ & 10.2$^\circ$, 7.6$^\circ$ & -- \\
$D$ (m), $D/R$ (s) & 0.22, 24 & 0.15, 22 & -- \\
$Q$ (kW/m) & 65 & 52 & -- \\
$N_C$, $\mathrm{Re}_\mathrm{eff}$ & 0.98, 23 & 0.79, 21 & -- \\
Peak $T_g$ (K) & 980 & 880 & -- \\
Minimum $Y$ & 0.056 & 0.153 & -- \\
Burned fraction at inflow & 0.65 & 0.66 & -- \\
\quad bottom / top row & 0.62 / 0.61 & 0.60 / 0.61 & -- \\
$u_\mathrm{in}$ (m/s) & 0.47 & 0.47 & -- \\
\bottomrule
\end{tabular}
\end{table}

\subsection{Fluctuating heat release}\label{sec:A2}

These runs were made with version 1 (in-bed burning) and the conclusions rest on the filtering by the needles described below, which does not depend on the inflow. With the in-bed heat release fluctuating by 10\% at 10~Hz, in phase over the bed (case A2), the time-averaged results were indistinguishable from A1. The spread rate, angles, flaming depth and heat release agreed closely. At the peak of the forcing cycle the oscillation in gas velocity is only about 2~cm/s, the gas temperature varies by about 4~K and the solid by 0.3~K. Half of the fluctuating heat goes directly into the needles, whose heat capacity filters a 10~Hz signal almost completely, and the other half heats the gas, which passes it to the needles within 0.01--0.05~s, shorter than the 0.1~s period. The gas therefore hardly expands and contracts, and the rectified effect on the mean flow is of order 0.1\%. The scaling estimate of a 0.4~m/s oscillation assumed that the fluctuating heat goes directly into expanding the gas, as it would in a flame.

More tests over a wider frequency range are needed to investigate the effects in greater detail. These are reserved for a follow-on study.

\subsection{Wind sweep with in-bed burning}\label{sec:sweep}

\begin{figure}[p]
\centering
\figorbox{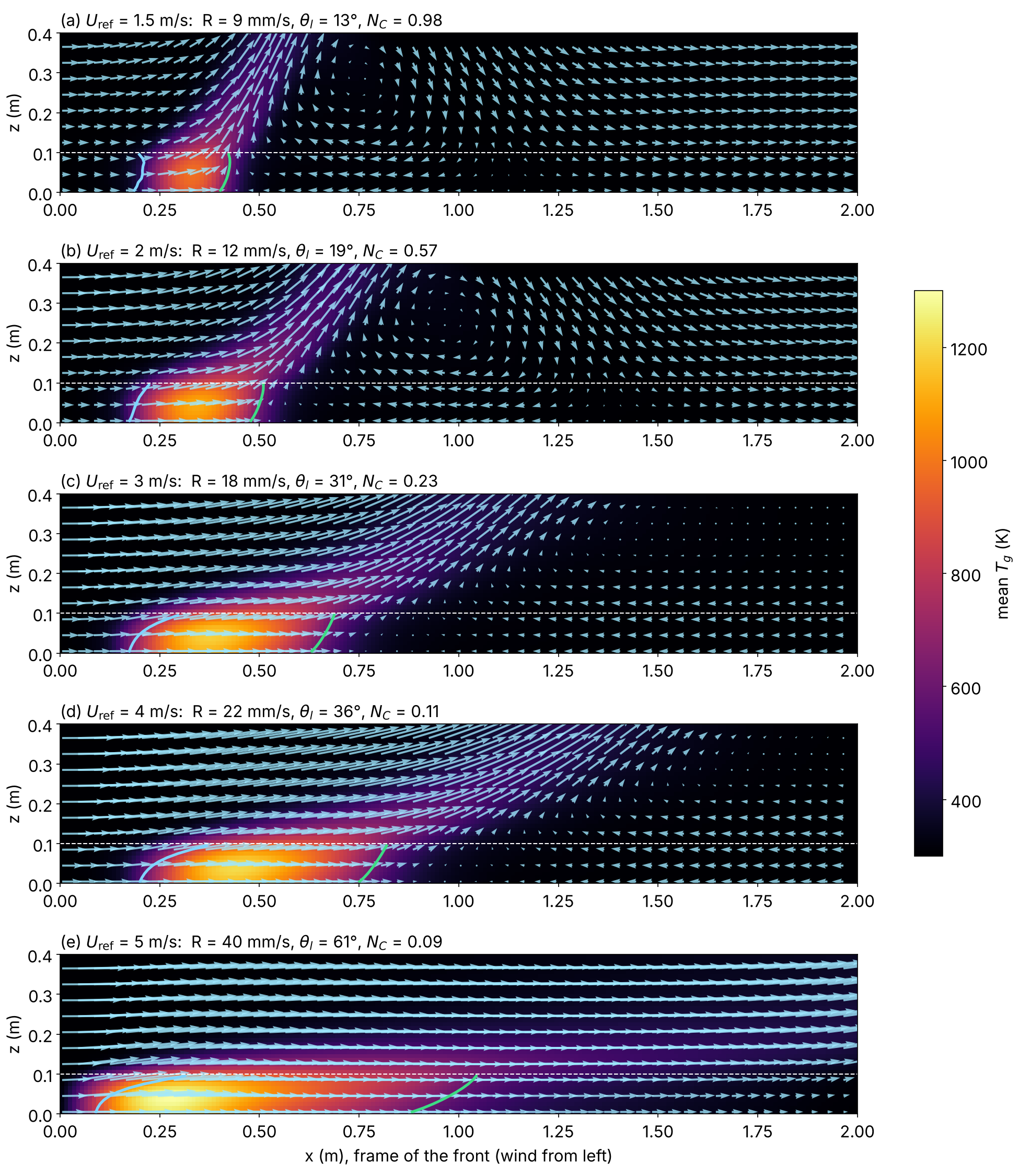}{\textwidth}
\caption{Time-averaged gas temperature and velocity in the frame of the front for the wind sweep with in-bed burning ($U_\mathrm{ref}=1.5$--5~m/s, 1~cm grid, version 2.1 inflow). Green: leading edge; light blue: burnout front; dashed white line: top of the bed. Up to 4~m/s the plume stands up or leans partly downwind and air flows back toward the fire through the bed ahead of it; at 5~m/s the plume is laid over the fuel and the leading edge leans strongly forward.}
\label{fig:sweepfields}
\end{figure}

\begin{figure}[t]
\centering
\figorbox{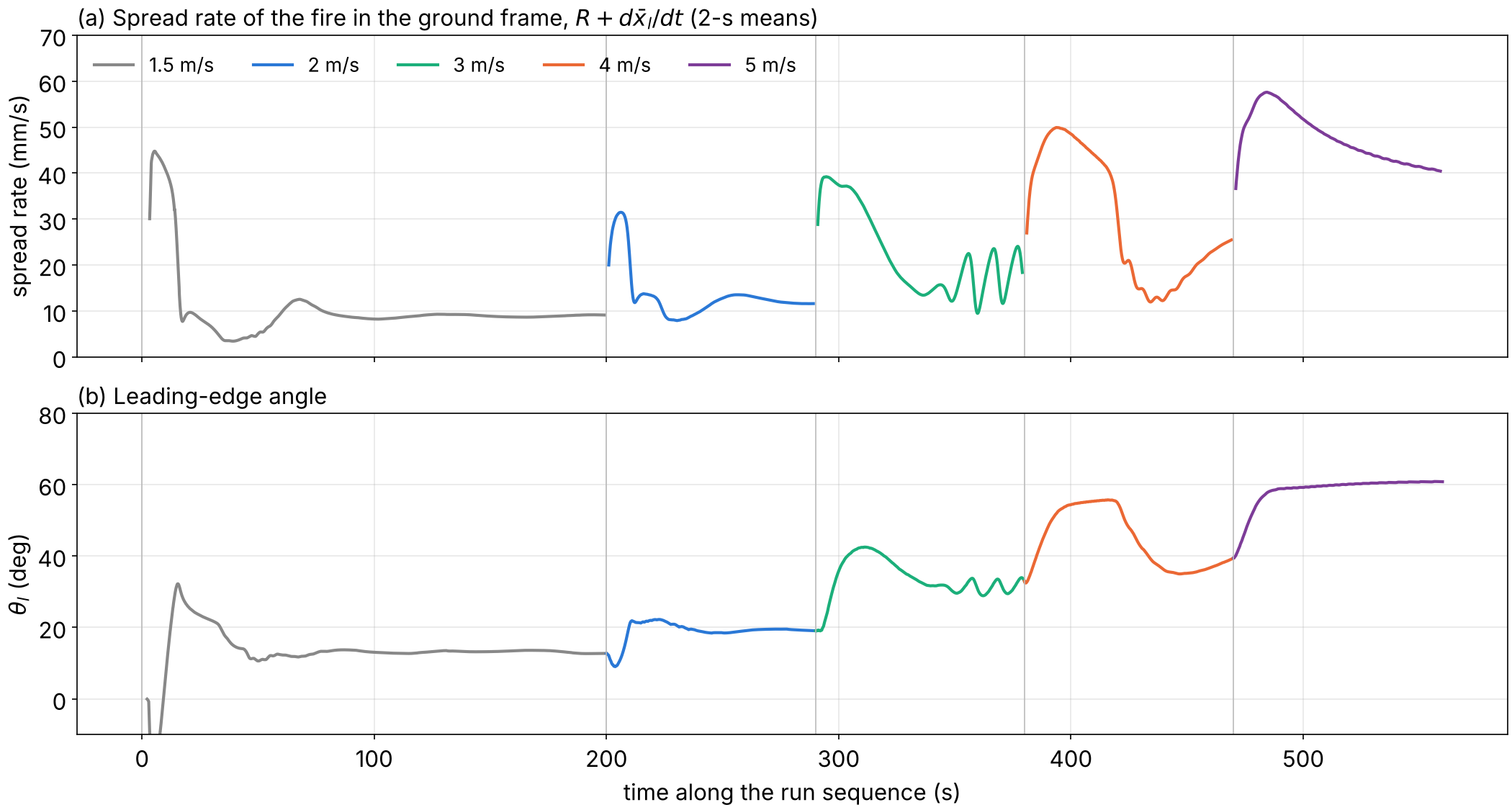}{\textwidth}
\caption{Spread rate of the fire in the ground frame (bed speed plus the drift of the leading edge, 2~s means) (a) and leading-edge angle (b) along the run sequence of the wind sweep: 1.5~m/s from rest (gray, 0--200~s), then 2, 3, 4 and 5~m/s for 90~s each. The spread is steady at 1.5 and 2~m/s after the first swing, swings irregularly at 3~m/s, and has not settled at 4 and 5~m/s.}
\label{fig:sweepts}
\end{figure}

\begin{figure}[t]
\centering
\figorbox{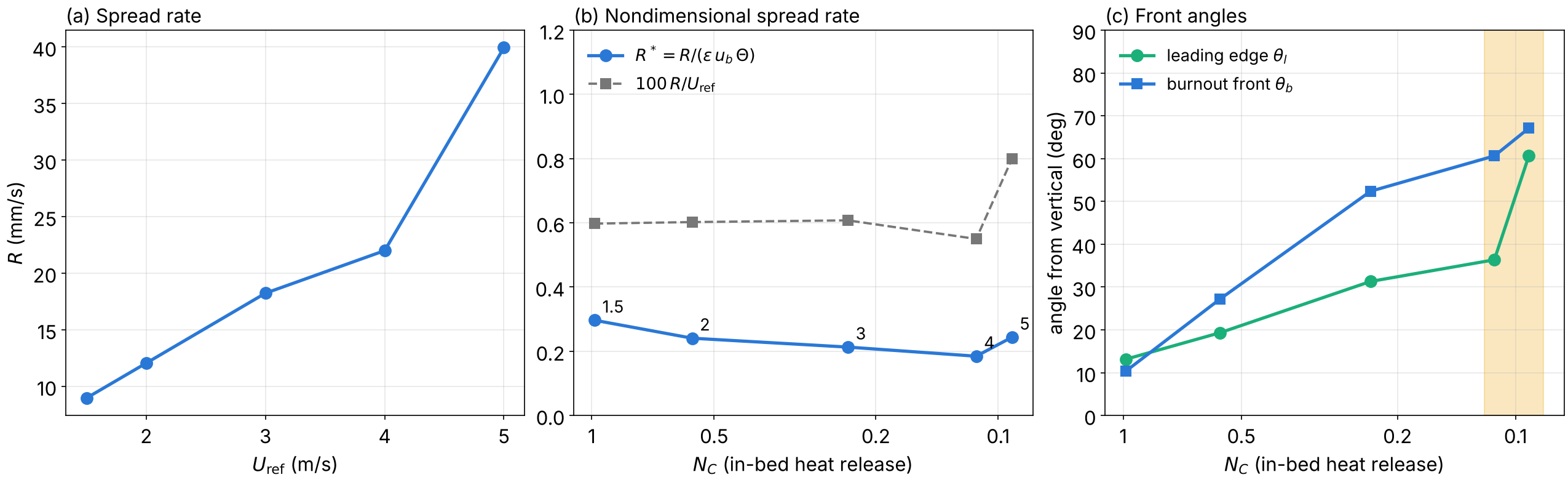}{\textwidth}
\caption{Wind sweep in nondimensional form. (a) Spread rate against wind. (b) Spread rate scaled by the in-bed heat balance, $R^*=R/(\epsilon u_b\Theta)$ (blue, labeled with $U_\mathrm{ref}$ in m/s), and $100R/U_\mathrm{ref}$ (gray), against Byram's number $N_C$ (decreasing to the right). (c) Leading-edge and burnout-front angles against $N_C$; shading marks the change of regime between 4 and 5~m/s. $N_C$ is based on the in-bed heat release.}
\label{fig:sweepnondim}
\end{figure}

Case A1 with in-bed burning was run at $U_\mathrm{ref}=2$, 3, 4 and 5~m/s by successive restarts from the 1.5~m/s run, each 90~s long, on the 1~cm grid (version 2.1 inflow; Table~\ref{tab:sweep}, Figs.~\ref{fig:sweepfields}--\ref{fig:sweepnondim}). Averages are over the last 30~s of each run.

From 1.5 to 4~m/s the plume stands up, or leans only partly downwind, and draws air back toward the fire through the bed ahead of it (Fig.~\ref{fig:sweepfields}a--d). At 1.5 and 2~m/s this return flow lies within about 0.05--0.9~m ahead of the leading edge and the in-bed wind recovers beyond it. At 3 and 4~m/s it reaches the downstream boundary, so the 2~m domain is too short to contain it. At 5~m/s the indraft has gone: the plume is laid over the fuel, the hot gas lies along the top of the bed far ahead of the front, and the flow is downwind everywhere (Fig.~\ref{fig:sweepfields}e). The change of regime therefore lies between 4 and 5~m/s, where the Byram number based on the in-bed heat release falls through about 0.1 (about 0.2 for the total heat release). Across it the leading edge tilts from 36$^\circ$ to 61$^\circ$ and the spread rate nearly doubles, from 22 to 40~mm/s. Below it the leading edge tilts gradually with the wind, from 13$^\circ$ at 1.5~m/s to 36$^\circ$ at 4~m/s, the burnout front from 10$^\circ$ to 61$^\circ$, and the flaming zone deepens from 0.22 to 0.56~m.

The spread is steady at 1.5~m/s, and at 2~m/s after one swing in the first 30~s after the change of wind (Fig.~\ref{fig:sweepts}). At 3~m/s it swings irregularly between about 11 and 24~mm/s, 10--15~s apart, over the last 40~s; at 4~m/s it fell from 50 to 13~mm/s after the change of wind and was still rising at the end of the run, and at 5~m/s it was still falling slowly. At 5~m/s the burnout front also reaches within 0.1~m of the inflow, where fuel leaves only 48\% burned. The values for 3--5~m/s are therefore indicative. This unsteadiness, in winds that bend the plume without laying it over, is examined with freely spreading fires in Section~\ref{sec:free}.

From 1.5 to 4~m/s the spread rate is close to a fixed fraction of the wind, $R/U_\mathrm{ref}=0.0055$--0.0061, and so of the in-bed wind over fuel: $R\approx0.8\,\epsilon u_b$ (0.67--0.81). The ratio $R^*=R/(\epsilon u_b\Theta)$ of Eq.~(\ref{eq:Rb}), with the peak mean gas temperature for $T_f$, is 0.19--0.30 (mean 0.24) and falls with the wind, because the peak gas temperature rises from 980 to 1210~K while the spread rate stays proportional to the wind. The spread rate of the in-bed mode is therefore described, over this range, by
\begin{equation}
R_b\approx0.8\,\frac{\rho_0c_p}{\rho_{s0}c_s}\,u_b\approx0.006\,U_\mathrm{ref},\qquad u_b\approx0.18\,U_\mathrm{ref},
\label{eq:Rbfit}
\end{equation}
or by Eq.~(\ref{eq:Rb}) with $c_b\approx0.24$ and the nominal $T_{ig}$: about a quarter of the heat carried by the in-bed wind at the peak gas temperature reaches the fuel ahead. The heat that matters is carried by gas that has already cooled. At the leading edge the in-bed gas is near 640~K.

\begin{table}[t]
\centering
\caption{Wind sweep with in-bed burning (case A1, version 1 chemistry with the version 2.1 inflow, 1~cm grid, 2~m $\times$ 0.4~m domain). The 1.5~m/s run is from rest (200~s, last 40~s); the others are 90~s restarts in sequence, averaged over their last 30~s. $u_b$ is the mean in-bed wind over fuel in the wind column, $u_\mathrm{in}$ that of the inflow over partly burned fuel, $\Theta=(T_{g,\max}-T_0)/(T_{ig}-T_0)$, and $R^*=R/(\epsilon u_b\Theta)$. $Q$ is the in-bed heat release.}
\label{tab:sweep}
\footnotesize\setlength{\tabcolsep}{4pt}
\begin{tabular}{lccccc}
\toprule
$U_\mathrm{ref}$ (m/s) & 1.5 & 2 & 3 & 4 & 5 \\
\midrule
$u_*$, $u_b$, $u_\mathrm{in}$ (m/s) & 0.11, 0.26, 0.47 & 0.14, 0.36, 0.63 & 0.20, 0.56, 0.91 & 0.25, 0.76, 1.16 & 0.30, 0.96, 1.31 \\
$R$ (mm/s) & 9.0 & 12.0 & 18.2$^a$ & 22.0$^b$ & 39.9$^b$ \\
$\theta_l$, $\theta_b$ & 13$^\circ$, 10$^\circ$ & 19$^\circ$, 27$^\circ$ & 31$^\circ$, 52$^\circ$ & 36$^\circ$, 61$^\circ$ & 61$^\circ$, 67$^\circ$ \\
$D$ (m) & 0.22 & 0.30 & 0.45 & 0.56 & 0.80 \\
$Q$ (kW/m) & 65 & 88 & 124 & 142 & 226 \\
$N_C$ & 0.98 & 0.57 & 0.23 & 0.11 & 0.09 \\
Peak $T_g$ (K), $\Theta$ & 980, 2.7 & 1110, 3.2 & 1180, 3.5 & 1210, 3.6 & 1290, 4.0 \\
$R^*$, $R/(\epsilon u_b)$ & 0.30, 0.81 & 0.24, 0.78 & 0.21, 0.75 & 0.19, 0.67 & 0.24, 0.97 \\
Indraft ahead of the front & yes & yes & yes$^c$ & yes$^c$ & no \\
Burned fraction at inflow & 0.65 & 0.65 & 0.64 & 0.62 & 0.48 \\
\bottomrule
\multicolumn{6}{l}{\footnotesize $^a$ swinging, 11--24 mm/s; $^b$ not settled at the end of the run; $^c$ reaching the downstream boundary.}
\end{tabular}
\end{table}

\subsection{Freely spreading fires}\label{sec:free}

\begin{figure}[t]
\centering
\figorbox{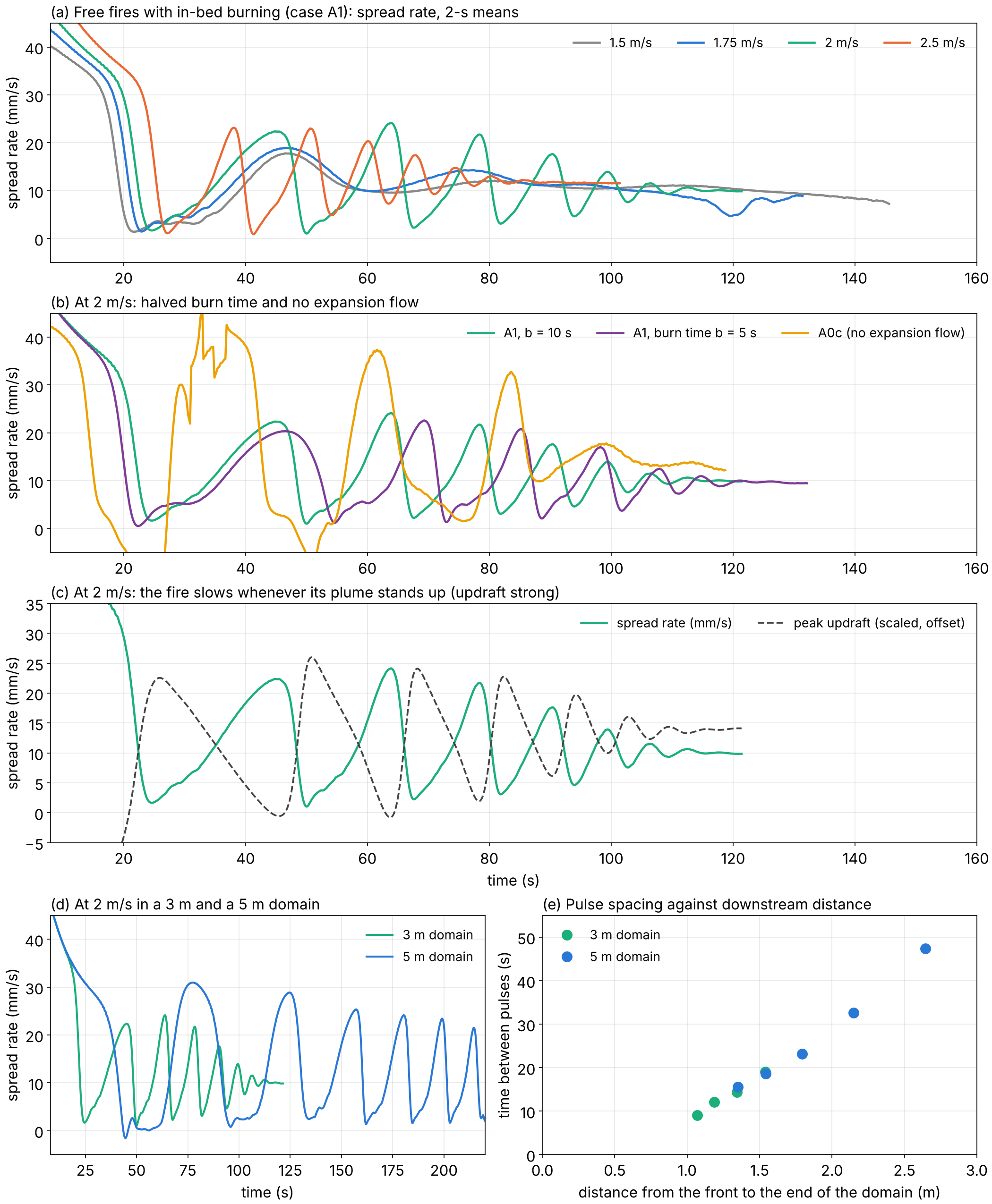}{\textwidth}
\caption{Free fires with in-bed burning (2~cm grid; 3~m domain in a--c). (a) Spread rate (2~s means) at four winds: after ignition the fire alternates between runs and stalls, most strongly near 2~m/s, and in this domain the cycles die out. (b) At 2~m/s, the reference fire (green), the same with the burn time halved (purple) and without the expansion flow (case A0c, orange). (c) At 2~m/s, the spread rate and the peak upward velocity in the plume (scaled and offset): the fire stalls whenever its plume stands up. (d) At 2~m/s in the 3~m and in a 5~m domain. (e) Time between successive runs in (d) against the distance from the front to the downstream end of the domain at the time: the period is set by the domain.}
\label{fig:free}
\end{figure}

A fire spreading freely, without the controller, is the direct test of the moving-frame runs, and it also shows the one unsteady behavior of the model's mean fire. In winds that are not yet strong enough to lay the plume over the fuel, but strong enough to bend it (here 1.75--2.5~m/s, $N_C\approx0.35$--0.9), the fire does not spread steadily after ignition. It alternates between fast runs and stalls. The fire runs while its plume leans over the fuel ahead, its heat release grows over the following seconds, the plume stands up and draws air back toward the fire through the bed ahead, and the fire stalls until the plume leans over again (Section~\ref{sec:feedback}). The stalling is robust; however, how often it recurs, and how fast it dies away, depend on the model domain, as shown below. The free fires were run with in-bed burning on the 2~cm grid in a 3~m domain, and at 2~m/s also in a 5~m domain (Table~\ref{tab:free}, Fig.~\ref{fig:free}).

At 1.5~m/s the free fire, after one cycle following ignition, spreads steadily at 11.0~mm/s with $\theta_l=20^\circ$ and $Q=86$~kW/m. The controlled fire on the same grid, with the version 2.1 inflow, spreads at 10.5~mm/s with $\theta_l=16^\circ$ and $Q=76$~kW/m (Appendix~\ref{app:grid}), so the moving frame reproduces the free fire to within 5\% in spread rate and 4$^\circ$ in angle. (The flaming depth $D$ is not a useful measure in a free run, because it integrates the whole partly burned strip behind the fire.)

Between 1.75 and 2.5~m/s the run--stall cycles are strongest (Fig.~\ref{fig:free}a). At 2~m/s in the 3~m domain the fire makes five runs between 45 and 100~s, the spread rate peaking at 22--24~mm/s and falling to 1--5~mm/s in the stalls between them, before it settles at 10~mm/s. At 2.5~m/s the cycles are shorter, and at 1.75~m/s there is one large cycle and then weak ones. The mean spread rate of the free fires changes little across this range, from 10.6 to 12.5~mm/s. With the controller the same behavior appears as single swings after a change of wind and as irregular swings at 3~m/s (Section~\ref{sec:sweep}).

Within each cycle the order of events is clear (Fig.~\ref{fig:free}c). The peak upward velocity in the plume is almost exactly out of phase with the spread rate (correlation $-0.97$ to $-0.99$ at zero lag). The fire runs while its plume leans over the fuel and stalls when the plume stands up. The heat release follows the spread rate by 1--6~s, and the leading edge tilts forward 2--5~s after spread accelerates.

Three tests at 2~m/s probe what sets the cycles (Fig.~\ref{fig:free}b,d,e). Without the expansion flow (case A0c) the swings are about twice as large. The spread rate reaches 33--47~mm/s and the fire stops entirely in the stalls, and the mean spread rate is higher (13--14~mm/s). Thermal expansion is therefore not the cause of the stalling -- it weakens it, plausibly because the forward push of expanding gas through the bed (Section~\ref{sec:expansion}) resists the indraft that stalls the fire.
Halving the burn time to 5~s leaves the cycles nearly unchanged, so the imposed burn time, and with it the depth of the flaming zone, does not set their timing. In a 5~m domain the cycles are larger and longer and hardly decay over 220~s, and in both domains the time between runs grows with the distance from the front to the downstream end of the domain, from 9~s at 1.1~m to 47~s at 2.6~m (Fig.~\ref{fig:free}d,e). The timing is set by the flow between the fire and the outflow boundary, in turn set by the plume or fire-induced flow. Since the plume has no length scale short enough to fit in a domain of a few meters (unstratified background; Section~\ref{sec:feedback}), the circulation eventually feels the boundaries. Held instead at a fixed distance from the boundary in the moving frame (1.4 or 2.2~m) with the controller slowed after the start, the fire settles and stays steady, so the cycles are a damped response, set off here by ignition, rather than a self-sustained oscillation.

\begin{table}[t]
\centering
\caption{Free fires with in-bed burning (3~m domain except the last row, 0.4~m high, 2~cm grid; Python implementation except the MATLAB run at 1.5~m/s). Spread rates are from the leading-edge position over the time before the front comes within 0.8~m of the end of the domain, after the first 40~s (60--120~s at 1.5~m/s); the range is that of 2~s means (5th to 95th percentiles). $N_C$ uses the in-bed heat release.}
\label{tab:free}
\small\setlength{\tabcolsep}{4pt}
\begin{tabular}{llcccc>{\raggedright\arraybackslash}p{3.4cm}}
\toprule
$U_\mathrm{ref}$ & Case & $R$ (mm/s) & Range (mm/s) & $\theta_l$ & $Q$ (kW/m), $N_C$ & Run--stall cycles \\
\midrule
1.5 m/s & A1 & 11.0 & 8--12 & 20$^\circ$ & 86, 1.3 & one, after ignition \\
1.75 m/s & A1 & 11.4 & 6--18 & 23$^\circ$ & 94, 0.90 & one large, then weak \\
2 m/s & A1 & 11.0 & 3--22 & 24$^\circ$ & 97, 0.62 & five, 19 to 9 s apart \\
2 m/s & A1, $b=5$ s & 10.2 & 3--20 & 28$^\circ$ & 115, 0.73 & five, 23 to 10 s apart \\
2 m/s & A0c & 13.9 & $-1$--35 & 19$^\circ$ & 116, 0.74 & four, 25 to 16 s apart, full stops \\
2.5 m/s & A1 & 12.5 & 5--20 & 27$^\circ$ & 106, 0.35 & five, 13 to 6 s apart \\
2 m/s & A1, 5~m domain & 13.1 & 0--29 & 28$^\circ$ & 109, 0.70 & six, 47 to 16 s apart, little decay \\
\bottomrule
\end{tabular}
\end{table}

\subsection{Pyrolysis and a gas-phase flame}\label{sec:flame}

\begin{figure}[p]
\centering
\figorbox{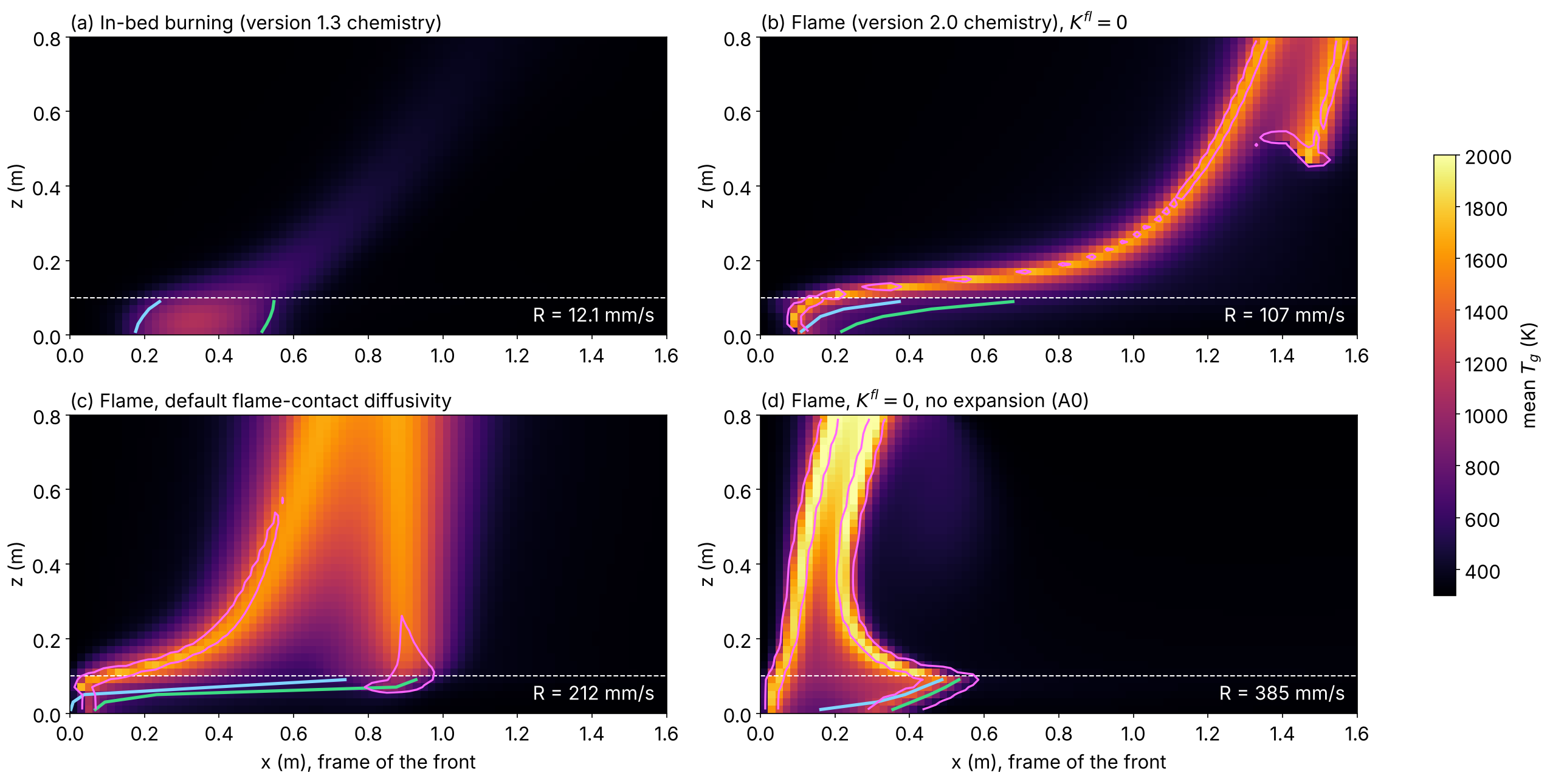}{0.95\textwidth}
\caption{Time-averaged gas temperature at $U_\mathrm{ref}=1.5$~m/s (2~cm grid, 2~m $\times$ 0.8~m domain, corrected inflow, shown to $x=1.6$~m): (a) in-bed burning; (b) the flame chemistry without the flame-contact diffusivity; (c) with the default flame-contact diffusivity; (d) as (b) but without the expansion flow (case A0). Green: leading edge; light blue: burnout front; magenta: flame (10\% of the peak heat release rate); dashed white line: top of the bed. With a flame, a thin hot sheet lies just above the bed for about a meter before the plume rises, and the top of the bed ignites far ahead of the base. Without the expansion flow the flame burns hotter and reaches into the bed.}
\label{fig:pyrofields}
\end{figure}

With the flame chemistry (version 2.1 adjusted inflow) at $U_\mathrm{ref}=1.5$~m/s (2~cm grid, 2~m $\times$ 0.8~m domain) the fire is, as expected, far more intense and faster than with in-bed burning (Table~\ref{tab:flame}, Fig.~\ref{fig:pyrofields}). Without the flame-contact diffusivity ($K^{fl}=0$, Section~\ref{sec:meanflow}), the front spreads at 107~mm/s, nine times faster than with in-bed burning in the same domain and grid (12.1~mm/s), with a nearly flat leading edge (80$^\circ$) and burnout front (72$^\circ$). The flame is a thin sheet at about 1800~K lying just above the bed, its hottest part rising from about 3 to 9~cm above the bed top over the first half meter (Fig.~\ref{fig:stability}), for about a meter downstream of the burning zone before it turns upward. Volatiles released from the hot top of the bed are swept downstream under the sheet and burn at its upper side where air diffuses down; the top needles are heated by this gas long before the base of the bed, so the fire runs along the top of the bed and burns downward. Only 19\% of the heat is released inside the bed, and oxygen in the flaming part of the bed is used up entirely. The fire is plume-dominated by Byram's measure ($N_C\approx13$ with the total heat release), but the plume rises only after the sheet has traveled about a meter. Because the flame leaves the fuel 97\% pyrolyzed, the adjustment to inflow changes this run by only 4\%.

With the default flame-contact diffusivity ($K^{fl}_x=0.1$, $K^{fl}_z=0.02$~m$^2$/s) the spread rate doubles, to 212~mm/s, the leading edge is 85$^\circ$, and the bottom of the bed is left largely unburned (only 6\% pyrolyzed in the bottom row at the inflow). The diffusivities above the bed rise about elevenfold along $x$ and threefold vertically, so a factor of 2.0 in spread rate is consistent with $R_s\propto K^{1/2}$ for an effective $K$ between the two, as in the one-dimensional model of \citet{Bebieva2020} and Eq.~(\ref{eq:Rs}). Eq.~(\ref{eq:Rs}) with $K=0.006$~m$^2$/s and $\tau_{ig}\approx0.7$~s gives 0.19~m/s, against the model's 0.11~m/s, so $c_s\approx1.2$ rather than 2.

The surface mode is robust to the other choices tested, in runs made before the inflow correction, when the reference flame run spread at 112~mm/s. A lighter bed of 1~kg~m$^{-2}$ (6~cm deep at the same packing) spread at 126~mm/s; a radiant fraction of 0.4 instead of 0.3 gave 113~mm/s; reducing the minimum eddy viscosity above the bed tenfold gave 101~mm/s; and the 1~cm grid gave the same result as the 2~cm grid within 4\% (Appendix~\ref{app:grid}). All the flame runs are steady. The heat release varies by less than 2\% over their last 10~s, and the flame never lifts off the bed.

Two weaknesses of the flame chemistry (version 2.0) appeared. First, the flame either holds as a hot sheet or fails to establish. With a radiant fraction of 0.5, or with 10\% fuel moisture, it did not ignite with a 3~s ignition, because the gas did not stay above the flame threshold once the pilot ended. Second, in the full low-Mach case A1 about 15\% of the volatile mass is lost numerically, because the species are advected while the gas expands sixfold (Appendix~\ref{app:verify}); in the Boussinesq case the volatile budget closes. Also, in the 0.8~m domain the flame reaches the top at this intensity, and only 43\% of the volatiles burn inside the domain, so a taller domain (about 1.2~m) is needed for quantitative heat release.

\begin{table}[t]
\centering
\caption{The flame chemistry (version 2.0) at $U_\mathrm{ref}=1.5$~m/s with the corrected inflow (version 2.1), 2~cm grid, 2~m $\times$ 0.8~m domain, against in-bed burning (version 1 chemistry) in the same domain and grid. $Q$ is the total heat release (in-bed only for in-bed burning), and $N_C$ follows $Q$. In-bed burning and the flame with $K^{fl}=0$ are MATLAB runs (averages over the last 40 and 30~s). The other two are Python runs of 80 and 60~s (averages over the last 30 and 20~s). $Y_\mathrm{bed}$ is the mean oxygen mass fraction in the bed between the burnout front and the leading edge.}
\label{tab:flame}
\small
\begin{tabular}{lcccc}
\toprule
 & In-bed & Flame & Flame & Flame, A0 \\
 & burning & $K^{fl}=0$ & default $K^{fl}$ & $K^{fl}=0$ \\
\midrule
$R$ (mm/s) & 12.1 & 107 & 212 & 385 \\
$\theta_l$, $\theta_b$ & 22$^\circ$, 38$^\circ$ & 80$^\circ$, 72$^\circ$ & 85$^\circ$, 84$^\circ$ & 66$^\circ$, 76$^\circ$ \\
$D$ (m) & 0.33 & 0.19 & 0.22 & 0.08 \\
$Q$ (kW/m) & 89 & 863 & 1516 & 5060 \\
Share of heat in the bed & 1 & 0.19 & 0.17 & 0.29 \\
$N_C$ & 1.4 & 13 & 23 & 77 \\
Peak mean $T_g$ (K) & 1100 & 1770 & 1740 & 2080 \\
$Y_\mathrm{bed}$ in the flaming zone & 0.07 & 0.00 & 0.00 & 0.06 \\
Volatiles burned & -- & 43\% & 71\% & 75\% \\
Pyrolyzed at inflow & -- & 0.97 & 0.55 & 0.96 \\
\quad bottom / top row & -- & 0.84 / 1.0 & 0.06 / 1.0 & 0.81 / 1.0 \\
\bottomrule
\end{tabular}
\end{table}

\subsection{Stability of the mean flame sheet}\label{sec:stability}

The mean flame sheet of the reference flame run ($K^{fl}=0$) is a hot wall jet, whose speed peaks at 2.7--3.2~m/s 0.11--0.21~m above the ground, where the gas is hottest (Fig.~\ref{fig:stability}). Above the maximum the speed falls off while hot gas lies under cold air, so the Richardson number is negative ($-0.6$ to $-1.4$ where the shear is largest) and the layer is unstable to both shear and convection. Below it, between the sheet and the bed, hot gas lies over cooler gas and the Richardson number is 0.5--1.5: the layer that separates the flame from the fuel is stable.

The linear stability calculation (Appendix~\ref{app:stability}) shows that the sheet is strongly unstable in principle. Without friction its fastest waves are 0.3--0.4~m long and grow at 6--8~s$^{-1}$. The model's eddy viscosity cuts the growth to about 4~s$^{-1}$ and lengthens the fastest waves to 0.5--0.8~m, and the numerical diffusion of the advection scheme cuts it further, to about 2.5~s$^{-1}$ for waves 0.8--1.0~m long, as long as the sheet itself. Gas crosses the 0.75~m sheet in about 0.35~s, so a small disturbance grows by a factor of only 2.5--4.5 before it is carried off. The eddy viscosity and numerical diffusion, and the short path over the bed, therefore keep the mean sheet steady. Over unburned fuel without a fire, the shear layer at the top of the bed is stable with the model's eddy viscosity and drag.

\subsection{Thermodynamic effects in the two modes}\label{sec:thermo}

\begin{figure}[t]
\centering
\figorbox{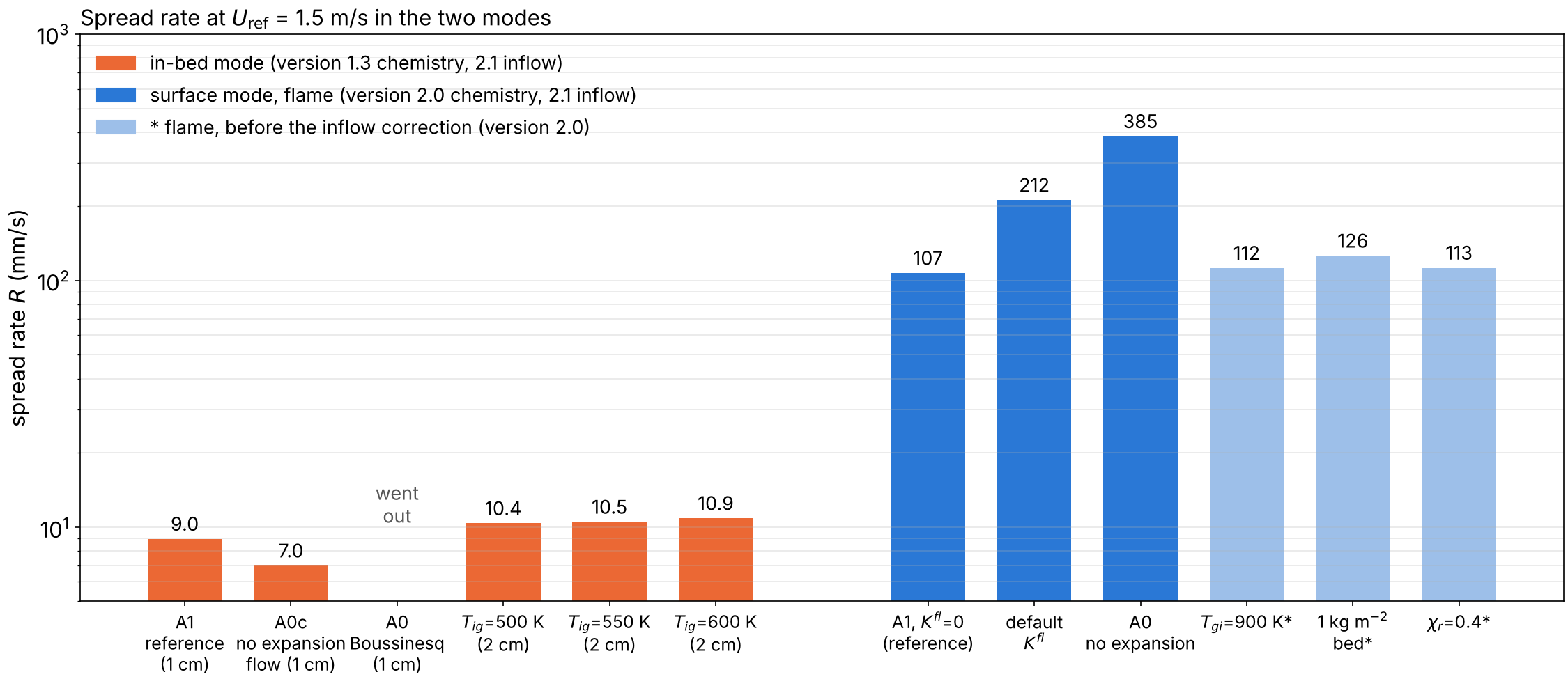}{0.95\textwidth}
\caption{Spread rate (logarithmic scale) for the in-bed mode (version 1 chemistry, left group) and the surface mode with a flame (version 2.0 chemistry, right group) at $U_\mathrm{ref}=1.5$~m/s, with the corrected inflow except the three light bars, made before the correction. Each group shows the reference case and the changes of Table~\ref{tab:thermo}; the in-bed Boussinesq fire (A0) went out. The two modes differ by about an order of magnitude; within each, the gas thermodynamics change the rate by tens of percent in the in-bed mode and by a factor of about four in the surface mode.}
\label{fig:modes}
\end{figure}

Table~\ref{tab:thermo} and Fig.~\ref{fig:modes} collect the effects of the heat capacity of the gas, its expansion and the ignition temperature on the two modes of spread.

In the in-bed mode (version 1 chemistry with the corrected inflow), the heat capacity decides whether the fire burns at all, and expansion changes the spread rate by tens of percent. The Boussinesq fire (A0) goes out. With the real heat capacity of hot gas but no expansion flow (A0c) the fire spreads at 7.0~mm/s, and the expansion flow speeds it by 28\%, to 9.0~mm/s, and tilts the fronts by about 3$^\circ$ (Section~\ref{sec:expansion}). Raising the ignition temperature from 500 to 600~K changes the spread rate by only 5\% (10.4 to 10.9~mm/s on the 2~cm grid, slightly faster at the higher temperature) and the leading edge by 3$^\circ$, far less than the 33\% slowing that Eq.~(\ref{eq:Rb}) would give if $T_{ig}$ set the heat needed. In version 1 the reaction is slow just above $T_{ig}$ (0.006~s$^{-1}$ at 550~K) and becomes fast only near 650~K, where the Arrhenius rate meets the cap, so the effective ignition temperature is set by the kinetics rather than by the switch. $T_{ig}$ in Eq.~(\ref{eq:Rb}) is best read as that effective temperature; using the nominal 550~K, as in Table~\ref{tab:sweep}, the difference is absorbed in the coefficient $c_b$.

In the surface mode, the flame-contact diffusivity, a property of the turbulence rather than of the gas, doubles the spread rate. Thermal expansion, however, is not overwhelmed by it. Without expansion (A0) the flame fire spreads 3.6 times faster, releases six times more heat and burns 75\% rather than 43\% of its volatiles; the leading edge is 14$^\circ$ less flat. Expansion therefore slows the flame fire, and the effect does not depend on the length of the domain: in a 4~m domain the two cases spread at 106 and 387~mm/s (Python implementation), within 1\% of the 2~m domain. In the reference flame run A1 the gas produced and heated in the bed blows out of its top (blowout), the oxygen in the flaming part of the bed is used up entirely, and the volatiles burn only where air reaches them above the bed. Without expansion, air reaches into the burning zone (where the mean oxygen fraction is 0.06), the share of the heat released inside the bed rises from 19\% to 29\%, and the flame burns hotter and closer to the fuel (Fig.~\ref{fig:pyrofields}d). This continues the finding with in-bed burning that expansion reduces the oxygen supply, but the effect is much larger with a flame, because the flame, not the needles, now releases most of the heat. The Boussinesq flame case is far outside the range where a Boussinesq approximation holds ($T/T_0\approx7$), so it measures the sensitivity of the model rather than a realistic alternative fire. The heat-capacity case A0c with a flame reached the 2500~K temperature cap in a large part of the flame and is not reported. Raising the flame ignition threshold from 800 to 900~K changed the spread rate by less than 1\% (before the inflow correction). So, once established, the flame is far hotter than either threshold, which therefore matters only for ignition and extinction.

\begin{table}[t]
\centering
\caption{Effect of the gas thermodynamics and of mixing on the spread rate in the two modes, at $U_\mathrm{ref}=1.5$~m/s. Changes are relative to the reference case of each mode. All runs use the corrected inflow (version 2.1) except those marked $^*$, which were made with version 2.0 and are compared with its reference flame run (112~mm/s).}
\label{tab:thermo}
\small
\begin{tabular}{p{3.8cm}p{5.0cm}p{2.2cm}p{3.3cm}}
\toprule
Mode & Change & $R$ (mm/s) & Effect \\
\midrule
In-bed (1 cm grid) & reference A1 & 9.0 & \\
 & heat-capacity change only, no expansion flow (A0c) & 7.0 & $-22\%$, $\theta_l-3^\circ$ \\
 & no heat-capacity change, no expansion (A0) & went out & \\
In-bed (2 cm grid) & $T_{ig}=$ 500 / 550 / 600 K & 10.4 / 10.5 / 10.9 & $+5\%$ over 100 K \\
Surface, flame (2 cm grid) & reference A1, $K^{fl}=0$ & 107 & \\
 & default flame-contact diffusivity & 212 & $\times2.0$, $\theta_l+6^\circ$ \\
 & no expansion (A0) & 385 & $\times3.6$, $\theta_l-14^\circ$ \\
 & flame threshold $T_{gi}=900$ K$^*$ & 112.5 & $<1\%$ \\
 & 1 kg m$^{-2}$ bed (6 cm deep)$^*$ & 126 & $+13\%$ \\
 & radiant fraction 0.4$^*$ & 113 & $+1\%$ \\
\bottomrule
\end{tabular}
\end{table}

\section{Discussion}\label{sec:discussion}

\subsection{Thermal expansion}\label{sec:brake}

The first aim was to find how thermal expansion of the gas affects the front. We began with the expectation that expansion would push hot gas ahead of the burning zone and so change the shape and speed of the front. With in-bed burning (version 1 chemistry) this does happen, but only modestly. The expansion flow pushes hot gas forward through the bed against the plume's indraft and speeds spread by 28\% relative to a gas with the real heat capacity but no expansion flow, while the fronts tilt by only about 3$^\circ$. Expansion also pushes the incoming air up and over the burning zone, so the oxygen in the bed falls from 0.15 to 0.06 and the flaming zone deepens by 44\%. The other thermodynamic change that comes with heating, the drop in the heat capacity of hot gas, decides whether the in-bed fire burns at all: with the heat capacity of cold air (A0) it goes out at the in-bed wind that a free fire receives.

With a flame (version 2.0 chemistry) the effect of expansion is reversed and much larger, slowing the fire. With expansion (A1) the flame fire spreads at 107~mm/s; without it (A0) at 385~mm/s, with six times the heat release. The cause is the oxygen supply, through what we call blowout. Gas released by pyrolysis and heated in the bed expands and blows out of the top of the bed. This outflow keeps air out of the burning zone: oxygen in the bed falls to zero, and the volatiles can burn only where air reaches them above the bed, in a flame held off the fuel that burns less than half of them within the domain. Without the expansion flow, air enters the burning zone, the flame burns hotter and closer to the fuel, and most of the volatiles burn. The main effect of expansion on a flaming fire is therefore an oxygen brake on spread, not the forward push of hot gas. In the in-bed fire the push wins, modestly, and the same reduction of oxygen shows only as longer burning; with a flame the flame, not the needles, releases most of the heat, and starving it of air outweighs any push. In two dimensions this is a robust result: air can reach the burning zone only from above or along the bed, and the blowout opposes both. Laboratory burns of pine-needle beds point the same way, since their heat release depends strongly on the permeability of the bed and the flow through it \citep{Simeoni2011,Santoni2014}. The size of the effect is less certain, because the Boussinesq flame case lies far outside the range of that approximation ($T/T_0\approx7$) and is best read as a measure of sensitivity.

A simple balance shows when the brake should act. Burning fuel releases gas into the bed at a volume rate, per unit length of fireline, of about $\sigma_gRT_f/(\rho_0T_0)$, where $\sigma_g$ is the fuel mass per unit area converted to gas and $T_f$ the gas temperature in the bed, while the wind brings air through the bed at the rate $u_bh$. Their ratio,
\begin{equation}
\Gamma=\frac{\sigma_g\,R\,T_f}{\rho_0T_0\,u_b\,h},
\label{eq:Gamma}
\end{equation}
measures how strongly the burning zone pushes the incoming air aside. With in-bed burning ($\sigma_g\approx1.1$~kg~m$^{-2}$, $R\approx9$~mm/s, $T_f\approx790$~K) $\Gamma\approx0.8$, and expansion only reduces the oxygen; with a flame ($\sigma_g\approx1.3$~kg~m$^{-2}$, $R\approx0.11$~m/s, $T_f\approx680$~K) $\Gamma\approx11$, and the burning zone is starved. $\Gamma$ is therefore an order of magnitude larger in the surface mode, where the brake acts, than in the in-bed mode. The primary distinction is between the two modes.

The blowout has two sources, the gas released by the needles and the expansion of gas on heating. In the in-bed fire the gas released is less than the air supplied through the bed ($\Gamma\approx0.8$), while in the flaming fire it is an order of magnitude more. Within the flaming fire a simple ratio gives the the scale of the sources. In the reference run the gas released, taken at ambient density, is about five times the air supplied through the bed, heating it to $T_f$ roughly doubles this, and heating the incoming air adds about one more, so the gas released accounts for about 40\% of the outflow and expansion on heating for about 60\%. Case A0 removes both, since its continuity equation has neither the expansion nor the mass source, so the brake measured here is that of the whole blowout. The outflow of gas from a burning surface is known in combustion as blowing, which weakens convective heating and keeps oxidizer from the surface. The blowout here is its counterpart in a porous surface fuel bed, enlarged by thermal expansion.

\begin{figure}[!htb]
\centering
\figorbox{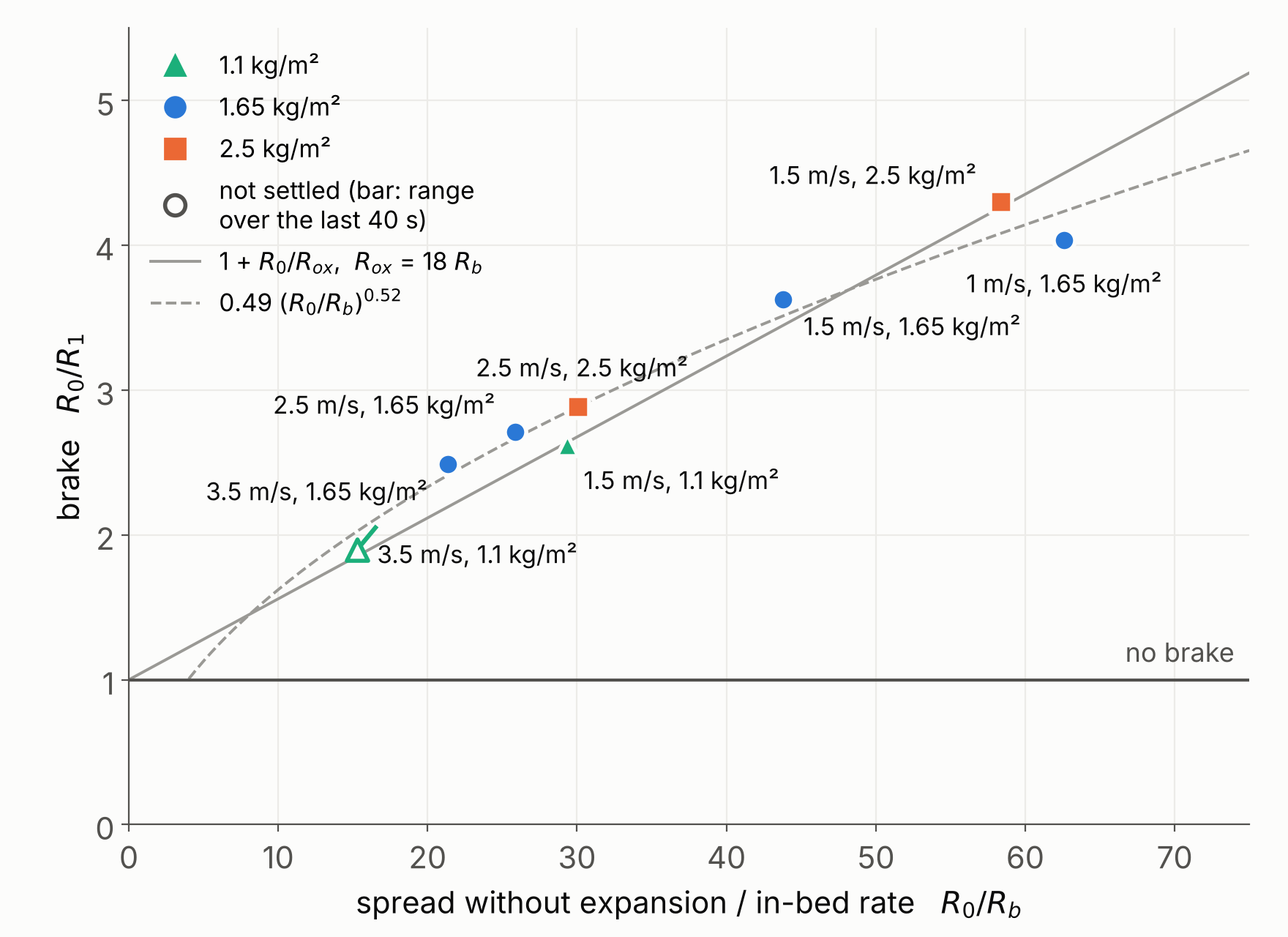}{0.72\textwidth}
\caption{The oxygen brake $R_0/R_1$ of the flame pairs in Table~\ref{tab:brake} against the spread rate without expansion in units of the in-bed rate, $R_0/R_b$. Symbols show the fuel load, labels the wind and load. Solid line: $1+R_0/R_\mathrm{ox}$ with $R_\mathrm{ox}=18\,R_b$ (two rates in series, 8\% rms); dashed: $0.49\,(R_0/R_b)^{0.52}$ (4.5\% rms); both are fitted to the seven settled pairs. Open symbol: the pair at 3.5~m/s and 1.1~kg~m$^{-2}$, whose run without expansion had not settled; the bar spans its range over the last 40~s. The pairs at 0.75~m/s, and at 1~m/s with 2.5~kg~m$^{-2}$, are not shown because their runs without expansion did not settle.}
\label{fig:brake}
\end{figure}

Pairs of flame runs with and without the expansion flow (Table~\ref{tab:brake}, Fig.~\ref{fig:brake}) show how the brake depends on the wind and the fuel load. At the standard load it weakens with wind, from a factor of 4.0 at 1~m/s to 2.5 at 3.5~m/s. At 1.5~m/s it strengthens with load, from 2.6 at 1.1~kg~m$^{-2}$ to 4.3 at 2.5~kg~m$^{-2}$, but at 2.5~m/s the heavier load raises it only from 2.7 to 2.9. All the settled pairs lie close to a single curve when the spread rate without expansion is measured in units of the in-bed rate, $R_0/R_b$. A square root, $R_0/R_1\approx0.49\,(R_0/R_b)^{0.52}$, fits them to 4.5\%. Nearly as good (8\%) is $R_0/R_1=1+R_0/R_\mathrm{ox}$ with $R_\mathrm{ox}\approx18\,R_b$, the rule for two rates in series, $1/R_1=1/R_0+1/R_\mathrm{ox}$. Hence, the braked fire behaves as if it were limited to a rate proportional to the in-bed wind, which supplies the air. The braked fires do spread at 8--16 times $R_b$, below that limit.

\begin{figure}[!htb]
\centering
\figorbox{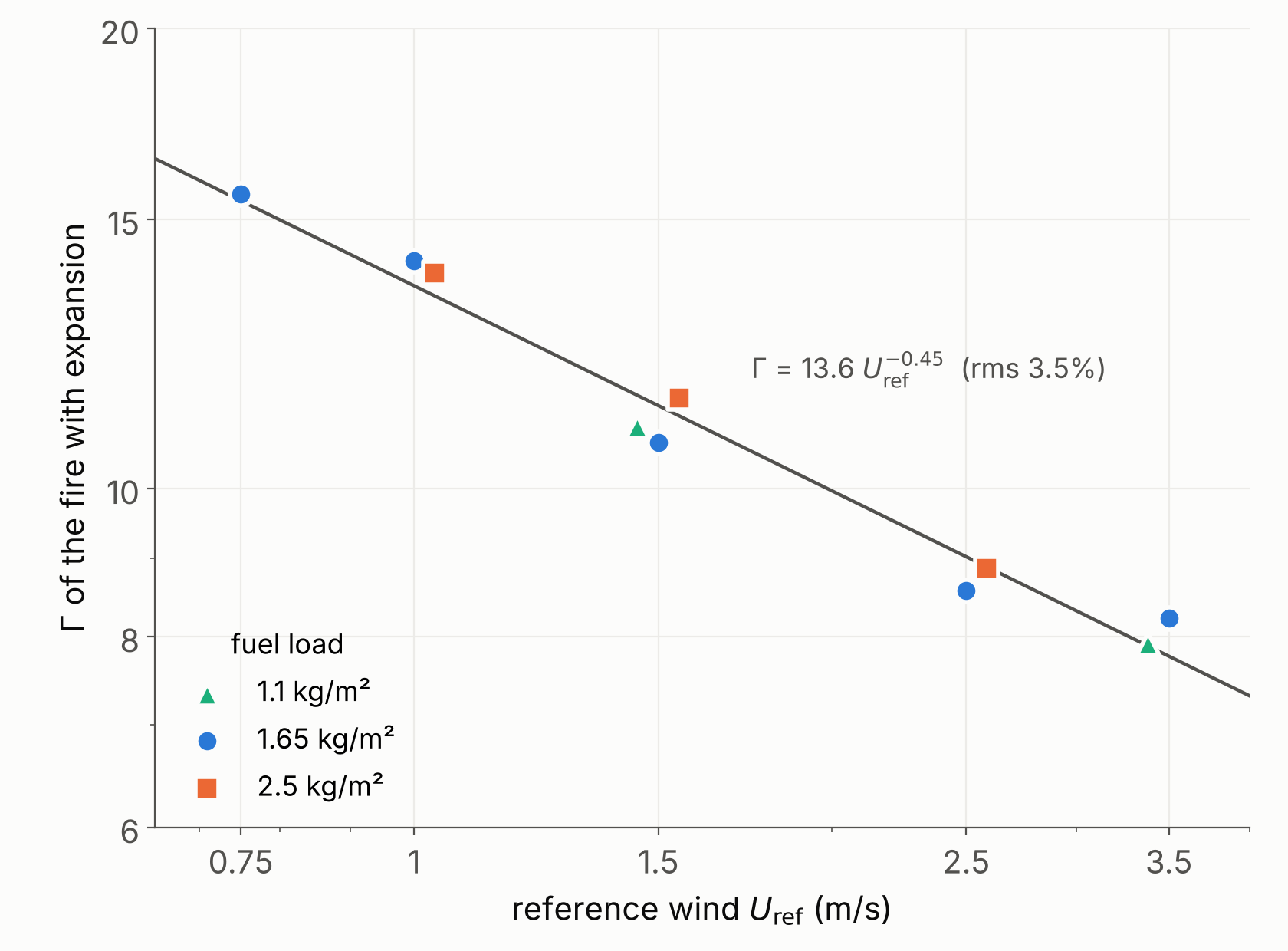}{0.6\textwidth}
\caption{$\Gamma$ (Eq.~\ref{eq:Gamma}) of the ten flame runs with expansion against the reference wind, by fuel load. Line: $\Gamma=13.6\,U_\mathrm{ref}^{-0.45}$ ($U_\mathrm{ref}$ in m/s), fitted to all ten runs (3.5\% rms); the load has no measurable effect. Points at the same wind are shifted slightly sideways so that they do not hide each other.}
\label{fig:gamma}
\end{figure}

$\Gamma$ itself does not predict the brake. In the runs with expansion it depends on the wind alone (Fig.~\ref{fig:gamma}): $\Gamma=13.6\,U_\mathrm{ref}^{-0.45}$ (with $U_\mathrm{ref}$ in m/s) fits all ten runs to 3.5\%, with no measurable dependence on the load, although the braked fire slows almost in proportion to the load ($R_1\propto(\beta\rho_ph)^{-0.8}$ at a given wind) while the fire without expansion slows much less. With wind the braked fire speeds up roughly as $U_\mathrm{ref}^{0.7}$, more slowly than the in-bed wind (about $U_\mathrm{ref}^{1.2}$ in this bed), so $\Gamma$ falls. This suggests that the brake holds $\Gamma$ of the flaming fire at a value set by the wind, near ten at 1.5~m/s, as a negative feedback on spread. $\Gamma$ marks the regime in which the brake acts rather than its strength. In the model the drag of the bed does not depend on the packing, so these runs change the load at a fixed in-bed wind; in a real bed denser packing would also slow the in-bed wind and should strengthen the brake further. Moist fuel, whose vapor adds to the gas released, should also be braked more strongly.

At the lightest winds the runs without expansion did not settle. These are the most plume-dominated fires in the set ($N_C\approx40$--70 with expansion and up to about 400 without), and their flames reach the top of the 0.8~m domain. At 0.75~m/s the A0 fire went out after ignition, and when started from the settled fire at 1~m/s it slowed steadily for 80~s; at 1~m/s with the heaviest load it sped up steadily for 60~s after ignition, and slowed steadily for 80~s when started from the settled fire at 1.5~m/s. These runs therefore do not determine the brake at light wind, and whether it keeps growing as the wind weakens is open. At 3.5~m/s with the lightest load the run without expansion still varied by about 10\% (brake 1.8--2.1).

\begin{table}[!htb]
\centering
\caption{The oxygen brake in flame runs with and without the expansion flow (version 2.0 flame chemistry with the version 2.1 inflow, no flame-contact diffusivity, 2~cm grid, 2~m $\times$ 0.8~m domain). $R_1$: full expansion (A1), averaged over the last 30~s of 80~s. $R_0$: no expansion (A0), averaged over the last 20~s; the A0 runs at 1 and 1.5~m/s were still speeding up after 60~s and were continued from their end state for another 60~s, which raised $R_0$ by 1--10\% (to 389~mm/s for the reference pair, against 385~mm/s in Tables~\ref{tab:flame} and \ref{tab:thermo}). The load is $\beta\rho_ph$, and $R_b=0.8\,\epsilon\,u_b$ with $u_b$ the in-bed wind over fresh fuel; the bed drag in the model does not depend on $\beta$, so $u_b$ depends only on the wind. $\Gamma$ (Eq.~\ref{eq:Gamma}) is that of the A1 run, with $T_f$ the mean gas temperature in the bed between the burnout front and the leading edge. Dashes: the A0 run did not settle (see text). $^*$Not settled: $R_0$ varied between 509 and 569~mm/s over the last 40~s. At 2.5 and 3.5~m/s more of the flame leaves the 0.8~m domain, so heat-release ratios are not compared; the domain check of the brake (Section~\ref{sec:thermo}) was made at 1.5~m/s only.}
\label{tab:brake}
\small
\begin{tabular}{cccccccc}
\toprule
$U_\mathrm{ref}$ (m/s) & $\beta$ & Load (kg~m$^{-2}$) & $R_1$ (mm/s) & $R_0$ (mm/s) & $R_0/R_1$ & $R_0/R_b$ & $\Gamma$ \\
\midrule
0.75 & 0.03  & 1.65 & 61  & --  & --  & --  & 15.6 \\
1.0  & 0.03  & 1.65 & 84  & 339 & 4.0 & 63  & 14.1 \\
1.0  & 0.045 & 2.48 & 58  & --  & --  & --  & 13.8 \\
1.5  & 0.03  & 1.65 & 107 & 389 & 3.6 & 44  & 10.7 \\
1.5  & 0.02  & 1.10 & 149 & 391 & 2.6 & 29  & 11.0 \\
1.5  & 0.045 & 2.48 & 80  & 346 & 4.3 & 58  & 11.5 \\
2.5  & 0.03  & 1.65 & 152 & 413 & 2.7 & 26  & 8.6 \\
2.5  & 0.045 & 2.48 & 111 & 320 & 2.9 & 30  & 8.9 \\
3.5  & 0.03  & 1.65 & 197 & 490 & 2.5 & 21  & 8.2 \\
3.5  & 0.02  & 1.10 & 277 & 526$^*$ & 1.9$^*$ & 15 & 7.9 \\
\bottomrule
\end{tabular}
\end{table}

The model represents an idealized line fire configuration. In three dimensions air can enter from the sides, and low-oxygen gases can blow out either side as well as up, weakening the blowout effect. However, this frontal zone, between the tongues of flame, could nevertheless be deficient in oxygen, and the effect might still operate at some level. The flame zone of a wind-driven fire is often broken along the fire-line into peaks, where flame rises, and troughs, where flame is pushed forward and down onto the fuel \citep{Finney2015}. In the model the braked flames are of the second kind. With expansion the flame lies over the bed near the front, held a few centimeters above the fuel, at all but the lightest wind, while without expansion it stands up (Fig.~\ref{fig:regimes}). The brake therefore acts on a flame lying over the fuel, as in the troughs. Speculatively, blowout from the bed under the troughs could still starve them of oxygen and so limit how far downwind the flame in a trough extends over unburned fuel, which is the flame contact that carries spread. Even where air from the sides removes the steady starvation, blowout would come and go with the bursts of flame, so expansion could still act as an intermittent drag on the spread rate. A three-dimensional model, or a two-dimensional one with a parameterized lateral supply of air, would test this.

\subsection{Two modes of spread}

The runs separate two modes of spread with different scalings. In the in-bed mode, heat is carried forward by the wind through the bed, and from 1.5 to 4~m/s the spread rate is a fixed fraction of the wind, $R_b\approx0.8\,\epsilon u_b\approx0.006\,U_\mathrm{ref}$ (Eq.~\ref{eq:Rbfit}); the small heat-capacity ratio $\epsilon$ makes it a slow thermal wave, and the relevant ignition temperature is that at which the fuel starts to burn quickly, not a nominal switch. In the surface mode, the flame heats the top of the bed from above, and the spread rate grows with the mixing roughly as $\sqrt{K/\tau_{ig}}$, the one-dimensional reaction--diffusion form \citep{Bebieva2020}. At 1.5~m/s the surface mode is about nine times faster than the in-bed mode in the same domain and grid, and 18 times faster with the default flame-contact diffusivity. Because $R_b\propto U$ while $R_s\propto U^{1/2}$ if $K$ scales with the surface-layer eddies, the in-bed mode should gain in relative importance at high winds, although with these numbers the two would become comparable only at winds well beyond the 5~m/s considered here. The flame runs at 0.75--3.5~m/s point the same way: the braked fire speeds up roughly as $U_\mathrm{ref}^{0.7}$, more slowly than $R_b$, so its spread rate falls from 16 to 8 times $R_b$ over this range (Section~\ref{sec:brake}).

The wind sweep with in-bed burning shows that the angle of the front is set mainly by the regime. While the plume stands up and draws air from ahead, up to 4~m/s, the leading edge tilts gradually with the wind, from 13$^\circ$ to 36$^\circ$; once the plume is laid over, at 5~m/s, it lies at 61$^\circ$ and the spread rate nearly doubles. The change of regime lies at a Byram number of about 0.1 based on the in-bed heat release (about 0.2 for the total), well below the value of about 1 commonly used to separate plume-dominated and wind-driven fires \citep{MorvanFrangieh2018}. In this bed the plume keeps drawing air from ahead until the wind is strong. The threshold depends on how $N_C$ is defined and, at at the higher winds of 3--4~m/s, on the domain, which is too short to contain the indraft.

Of the thermodynamic properties of the gas and fuel, the ignition temperature matters least in both modes. With in-bed burning the onset of fast burning is set by the kinetics, and with a flame the flame is far hotter than any threshold. With in-bed burning the drop in the heat capacity of hot gas keeps the fire alight, and expansion speeds it by about a quarter; with a flame, expansion, through the blowout that limits the air supply to the flame, is the largest of the effects tested.

\subsection{Stalling spread and the plume}\label{sec:feedback}

In winds that bend the plume without laying it over, the model fire alternates between fast runs and stalls (Section~\ref{sec:free}), contrary to the steady mean fields anticipated in Section~\ref{sec:anticipate}. The order of events suggests a feedback loop. When the plume leans over the fuel ahead, hot gas lies over the fuel and the fire speeds up. More fuel enters the flaming zone and the heat release grows over a few seconds, which strengthens the plume. The plume stands up and draws air back toward the fire through the bed ahead, which cools the fuel ahead and stalls the leading edge. With slower spread the heat release falls, and the wind lays the plume over again. The upwind supply of air through the bed and the downwind entrainment act together, the first carries heat forward and limits how fast the fuel burns, and the second, through the indraft, switches the fire between runs and stalls. Thermal expansion opposes the stalls since without the expansion flow the swings are twice as large.

The stalls occur where the plume is close to attaching to the ground. In large-eddy simulations of a line fire in a cross-wind, \citet{Verma2022} found that the plume changes abruptly from a tilted plume, detached from the ground, to one attached to it at Byram numbers between 0.5 and 1.3, whereas an integral plume model, in which the far-field plume angle is set by $N_C$ alone, changes smoothly and misses the attachment. Experiments with wind-driven line burners find the local heating of the downstream surface largest near the transition from attached to detached flames \citep{TangMillerGollner2017}. The free fires here run and stall at $N_C\approx0.35$--0.9, the same range as in the simulations, and alternate between the two states. In the first the fire runs while the plume lies over the fuel and in the second it stalls when the plume lifts off. Two dimensions favor attachment, as in trenches whose side walls block lateral entrainment \citep{Verma2022}, so the model may overstate how readily the plume attaches. Whether expansion shifts the point of attachment, for example by supplying gas beneath the leaning plume, the runs do not show directly, they show only that it weakens the swings.

The timing of the cycles is not a property of the fire. Halving the burn time leaves the cycles unchanged, so the depth of the model's flaming zone, about twice what measured burnout times would give \citep{Currie2019}, does not supply the delay. Instead the time between runs grows with the distance to the downstream boundary, and a fire held at a fixed distance settles to steady. In two dimensions an upright line plume has no length scale shorter than the plume scale $L_B$ of Section~\ref{sec:turbscale}, a few hundred meters, which in the atmosphere is set by the depth and stratification of the boundary layer. The air that the plume draws in therefore fills whatever domain it is given, and the boundary sets the time the flow takes to adjust. A time scale independent of the domain would need a plume-resolving model at that scale. The robust result is the stall itself: an upright plume drawing air back through the bed can halt a fire that a leaning plume drives forward.

\subsection{Strengths and limitations of the model}

The model is simple enough to run on a laptop and to interpret. The frame moving with the front and the controller keep the front in a short domain, so that its shape and speed can be averaged over long runs, and with the inflow taken from the partly burned fuel leaving the domain the controlled fire reproduces a freely spreading one to within 5\%. The wind is forced in a way that makes the near-bed wind independent of the domain, and the in-bed wind is calibrated against wind-tunnel profiles. The low-Mach formulation separates thermal expansion cleanly from compressibility, and the cases A0, A0c and A1 separate the heat-capacity and expansion-flow effects. Two forms of the chemistry, one with a flame and one without, separate the in-bed and surface modes of spread. The results follow simple scalings for the spread rate in each mode, which makes them easier to carry beyond this particular bed.

There are a number of key limitations to be noted. The model is two-dimensional and represents eddies by prescribed coefficients, so it describes the mean fire. It cannot produce flame lift-off, puffing or the streaks along the wind that carry flame contact in real fires \citep{Speer_Goodrick_2022}, and the surface mode depends directly on the prescribed mixing. In the flame version the mean flame is a steady sheet at about 1800~K, hotter and more attached to the bed than the time-averaged flame of a real fire, so the surface mode is probably too strong. Spread rates of 0.1--0.2~m/s at 1.5~m/s are several times larger than typical laboratory needle-bed spread rates at similar winds, which are typically a few centimeters per second.

Fuel moisture effects have not been explored here, but are a key component of real wildland fires. Finally, there are computational constraints on the runs, for example, the wind-sweep runs at 3--5~m/s had not settled, the 2~m domain is too short to contain the indraft at 3--4~m/s, and at 5~m/s the burnout front reaches nearly to the inflow. A larger domain with more fully developed wind and fire-atmosphere interactions would capture more of the behavior linked to flow dynamics.

\section*{Acknowledgements}
The MATLAB analysis code and parts of the text were developed with the assistance of Claude (Anthropic), an AI model; the author checked the methods and results and takes full responsibility for the content. Partial support for
this work came from National Science Foundation grants AGS-2427321 and
AGS-2427323. The author has no relevant interests, financial or otherwise, to disclose.

\begin{appendices}

\section{Model development}\label{app:model}

This appendix collects the lessons from developing the model, the tests of domain size, resolution and mixing, and the verification against an independent implementation.

\subsection{Model development}\label{app:dev}

\paragraph{In-bed burning.} Several choices were forced by early runs. Without a cap, the Arrhenius rate ran away: faster burning heated the fuel, which burned faster still, and the solid approached 4000~K; the cap at $1/b$ stands in for the missing limit set by the release and burning of volatiles. Without oxygen, nothing limited burning by the air supply and in-bed temperatures exceeded 2000~K; with oxygen they settle near 1100--1200~K. Removing the cap with oxygen as the only limit made burning collapse into thin layers where air enters and drove the solid to 2500~K, because in this version the fuel itself reacts with oxygen. A linearization of radiation about $T_r$ but anchored at $T_0$ overstated emission about threefold at 800--1000~K and quenched the fire; the chord form fixed this. On coarse grids, the ignition strip must span at least three cells.

\paragraph{Inflow.} Up to version 2.0 the inflow was the wind column over fully burned ground, as if the burned bed were cleared behind the fire. Fires with in-bed burning, which leave the fuel only 60--65\% burned, then received a much stronger in-bed wind than a freely spreading fire, whose wind crosses that partly burned fuel: at 1.5~m/s (2~cm grid) they spread at 18~mm/s against 11~mm/s for a free fire, with a leading edge about 10$^\circ$ more tilted, and the run at 2~m/s on the 1~cm grid oscillated with a period of about 50~s. A controlled run whose inflow column was computed for ground with 35\% of the drag of fresh fuel, as behind a free fire, spread at 10.4~mm/s, close to the free fire. Version 2.1 therefore computes the inflow column from the fuel leaving the domain. Relaxing the inflow toward it within 2~s cut the in-bed wind so abruptly, when partly burned fuel first reached the inflow after the controller started, that the weaker fire of case A0c went out; with 20~s it settles to the same state as with 2~s and A0c survives. The earlier in-bed results are superseded by those reported here. With a flame the fuel leaves 97\% pyrolyzed, and the correction changes the reference run by 4\%.

\paragraph{Pyrolysis and flame.} Without a pilot during ignition the strip pyrolyzed before its gas reached the flame threshold, and the volatiles blew away unburned. Char oxidation with only a kinetic rate drove glowing char to the 2500~K cap; limiting it by the supply of oxygen to the needle surface, and letting the solid radiate as $T^4$ above $T_r$, brought the solid to 1250--1350~K. A mixing-limited flame with $\tau_\mathrm{mix}=0.1$~s released its heat too diffusely to keep the gas above the flame threshold after ignition, and the fire went out; the fast-chemistry flame is used instead. Forcing switched on during ignition put the fire out, so forcing now starts after the ignition hold. In the Boussinesq cases the dilution of species by the gas produced must be omitted, because their continuity equation has no mass source; with it, 38\% of the volatiles were lost.

\subsection{Domain, resolution and mixing}\label{app:grid}

\paragraph{Domain height.} An early version held the wind fixed at the top of the domain. Doubling the domain from 1~m $\times$ 0.4~m to 2~m $\times$ 0.8~m then changed the spread rate from 27.0 to 33.6~mm/s and the leading-edge angle from 28.0$^\circ$ to 31.0$^\circ$, but the comparison was confounded because the taller domain had weaker wind near the bed. The stress forcing used since removes that dependence of the near-bed wind. With stress forcing and in-bed burning on the 2~cm grid (version 2.1 inflow), the fire spreads 15\% faster in a 0.8~m domain than in a 0.4~m domain (12.1 and 10.5~mm/s), and its fronts are more tilted (leading edge 22$^\circ$ against 16$^\circ$, burnout front 38$^\circ$ against 18$^\circ$), so in the plume-dominated regime the front is sensitive to the upper boundary, which the plume reaches.

\begin{figure}[t]
\centering
\figorbox{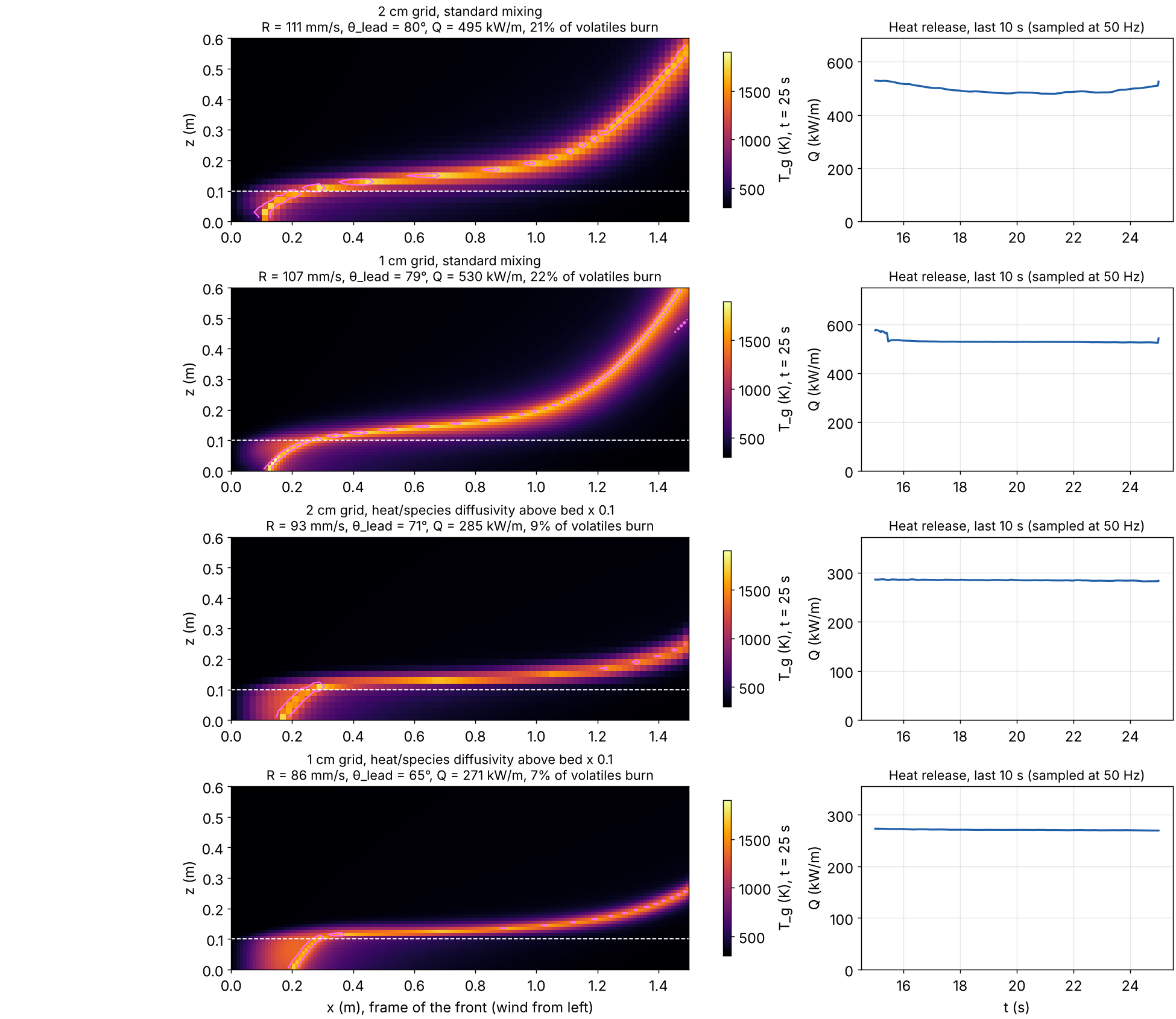}{\textwidth}
\caption{Gas temperature at $t=25$~s (left; magenta: flame) and heat release over the last 10~s (right) for the 2~cm and 1~cm grids, with standard mixing and with the heat and species diffusivity above the bed reduced tenfold ($K^{fl}=0$, 1.5~m $\times$ 0.6~m domain, $U_\mathrm{ref}=1.5$~m/s). The flame is a steady sheet in all four.}
\label{fig:gridmix}
\end{figure}

\paragraph{Grid spacing.} With in-bed burning in the 0.4~m domain (version 2.1 inflow), the 2~cm grid gives a 17\% faster front than the 1~cm grid (10.5 against 9.0~mm/s), a leading edge 3$^\circ$ and a burnout front 8$^\circ$ more tilted (16$^\circ$ and 18$^\circ$, against 13$^\circ$ and 10$^\circ$). On the 2~cm grid the ignition temperature $T_{ig}=500$, 550 and 600~K gives 10.4, 10.5 and 10.9~mm/s with leading edges of 19$^\circ$, 16$^\circ$ and 16$^\circ$. Results with in-bed burning are therefore quoted for the 1~cm grid, and comparisons are always made on a common grid. With a flame, runs of 25~s in a 1.5~m $\times$ 0.6~m domain gave 111 and 107~mm/s and leading edges of 80$^\circ$ and 79$^\circ$ on the 2~cm and 1~cm grids (Fig.~\ref{fig:gridmix}).

\paragraph{Mixing above the bed.} To test whether weaker mixing lets the flame lift off, the diffusivity of heat and species above the bed was reduced tenfold with the momentum viscosity unchanged, and, separately, the viscosity and diffusivity above the bed were reduced five- and tenfold while keeping the inflow wind and $u_*$ of the standard wind column. All these runs stayed steady (heat release varying by 0.1--0.2\%), and the flame burned less, 7--10\% of the volatiles instead of 22\%, because less mixing brings less air to it; the spread rate fell to 86--93~mm/s (Table~\ref{tab:gridmix}). Two reasons are likely. The flame sheet is only 2--3 cells thick, and at such a peak the limiter of the advection scheme falls back to first order, adding a numerical diffusivity of order $|u|\Delta x/2\approx0.01$~m$^2$/s, as large as the eddy coefficients themselves. With the viscosity reduced, this numerical diffusion still damps the waves on the sheet, and the sheet remains too short for them to grow far (Section~\ref{sec:stability}). In two dimensions only waves and rolls with their axes across the wind are possible; convective rolls aligned with the wind, which the shear does not oppose, need the third dimension.

\begin{table}[t]
\centering
\caption{Resolution and mixing tests with a flame (version 2.0, $K^{fl}=0$, 1.5~m $\times$ 0.6~m domain, 25~s runs, averages over the last 10~s, $U_\mathrm{ref}=1.5$~m/s). $K$ is the diffusivity of heat and species, $\nu_t$ the eddy viscosity; the inflow wind and $u_*$ are unchanged. The fluctuation is the standard deviation of the detrended heat release over the last 10~s, relative to its mean. In this smaller domain the flame reaches the top, so $Q$ is lower than in Table~\ref{tab:flame}.}
\label{tab:gridmix}
\small
\begin{tabular}{lccccc}
\toprule
Run & $R$ (mm/s) & $\theta_l$ & $Q$ (kW/m) & Volatiles & Fluctuation \\
 & & & & burned & of $Q$ \\
\midrule
2 cm, standard mixing & 111 & 80$^\circ$ & 495 & 21\% & 2.4\% \\
1 cm, standard mixing & 107 & 79$^\circ$ & 530 & 22\% & 1.4\% \\
2 cm, $K$ above bed $\times0.1$ & 93 & 71$^\circ$ & 285 & 9\% & 0.1\% \\
1 cm, $K$ above bed $\times0.1$ & 86 & 65$^\circ$ & 271 & 7\% & 0.1\% \\
1 cm, $\nu_t$ and $K$ above bed $\times0.2$ & 91 & 71$^\circ$ & 316 & 10\% & 0.2\% \\
1 cm, $\nu_t$ and $K$ above bed $\times0.1$ & 87 & 67$^\circ$ & 287 & 8\% & 0.1\% \\
\bottomrule
\end{tabular}
\end{table}

\subsection{Verification}\label{app:verify}

The MATLAB model was tested with an independent re-implementation in Python that follows the same discretization step by step. Its version 1 (in-bed burning) run of case A1 at $U_\mathrm{ref}=1.5$~m/s on the 1~cm grid reproduced the MATLAB results to four or five significant figures, and version 2.0 (which added the flame) run with the in-bed chemistry reproduces version 1 exactly for cases A1 and A2. Version 2.1 (corrected inflow) run with the earlier inflow reproduces version 2.0 exactly; with its own inflow, the MATLAB and Python runs of A1 with in-bed burning on the 2~cm grid agree to the digits shown (10.50~mm/s, 16.2$^\circ$, 76~kW/m), and the free fire at 1.5~m/s spreads at 11.0~mm/s in MATLAB and 10.8~mm/s in Python. A budget of the volatile mass, tracking every step of the species update, closes to 99.9\% in the Boussinesq case; in case A1 about 15\% of the volatiles released are neither burned nor carried out of the domain, a numerical loss of the non-conservative advection under strong expansion that also affects oxygen. The forcing options added in version 2.0 respond as intended: forcing the flame heat release by $\pm50\%$ at 3~Hz makes the heat release swing between 570 and 1170~kW/m, and $\pm30\%$ gusts at 1~Hz between 770 and 950~kW/m. Apart from the free fire at 1.5~m/s, the free fires (Section~\ref{sec:free}) and the reruns of the flame runs with the version 2.1 (corrected) inflow were made with the Python implementation. The stability calculation (Appendix~\ref{app:stability}) was also made in Python.

\section{Linear stability of the mean flame sheet}\label{app:stability}

\paragraph{Problem.} We consider two-dimensional normal modes $\psi(z)\,e^{ikx+\sigma t}$ on parallel profiles of wind speed $U(z)$ and gas temperature $\bar T(z)$ taken from the time-averaged fields of the reference flame run ($K^{fl}=0$, $U_\mathrm{ref}=1.5$~m/s, 2~cm grid) at a given $x$. That run was made with version 2.0 (flame, inflow over fully burned ground); with the corrected inflow of version 2.1 it spreads 4\% faster and has a nearly identical flame sheet, so the analysis is not repeated. With the Boussinesq approximation, $N^2=(g/\bar T)\,d\bar T/dz$, a buoyancy perturbation $b$, and $u=\psi'$, $w=-ik\psi$, the linearized vorticity and buoyancy equations are
\begin{align}
\sigma(D^2-k^2)\psi&=-ikU(D^2-k^2)\psi+ikU''\psi-ikb+\nu(D^2-k^2)^2\psi-\mathcal D(D^2-k^2)\psi-\mathcal D'\psi',\\
\sigma b&=-ikUb+ikN^2\psi+\kappa(D^2-k^2)b,
\end{align}
where $D=d/dz$, $\nu$ is the viscosity, $\kappa=\nu$ the diffusivity of heat ($\mathrm{Pr}_t=1$), and $\mathcal D(z)$ the linear drag inside the bed for the local fuel and temperature (Section~\ref{sec:model}), zero above the bed. At the ground and at the top of the domain $\psi=\psi''=0$ (no normal flow, free slip) and $b=0$. Without viscosity and drag the equations reduce to the Taylor--Goldstein equation. The growth rate is the largest real part of $\sigma$ at each wavenumber, and $-\mathrm{Im}(\sigma)/k$ is the speed of the wave.

\paragraph{Numerics and checks.} The profiles are interpolated from the 2~cm model grid with cubic splines, and the equations are discretized with second-order finite differences on 240 levels, which gives a generalized eigenvalue problem; with 400 levels the growth rates change by less than 0.01~s$^{-1}$. For the hyperbolic-tangent shear layer $U=\tanh z$ at a Reynolds number of 1000 the calculation gives a peak growth rate of 0.188 at wavenumber 0.44, against Michalke's inviscid 0.190 \citep{Michalke1964}. With a hyperbolic-tangent temperature profile of the same thickness the peak growth falls to 0.124, 0.044 and 0.001 as the minimum Richardson number rises through 0.1, 0.2 and 0.3, consistent with the stability limit of $1/4$ \citep{Miles1961,Howard1961,Hazel1972}. Three viscosities are used: $10^{-4}$~m$^2$/s (nearly inviscid), the model's eddy viscosity at the shear maximum (0.005--0.007~m$^2$/s), and that plus 0.01~m$^2$/s for the numerical diffusion of the advection scheme at the sheet (Appendix~\ref{app:grid}).

\begin{figure}[t]
\centering
\figorbox{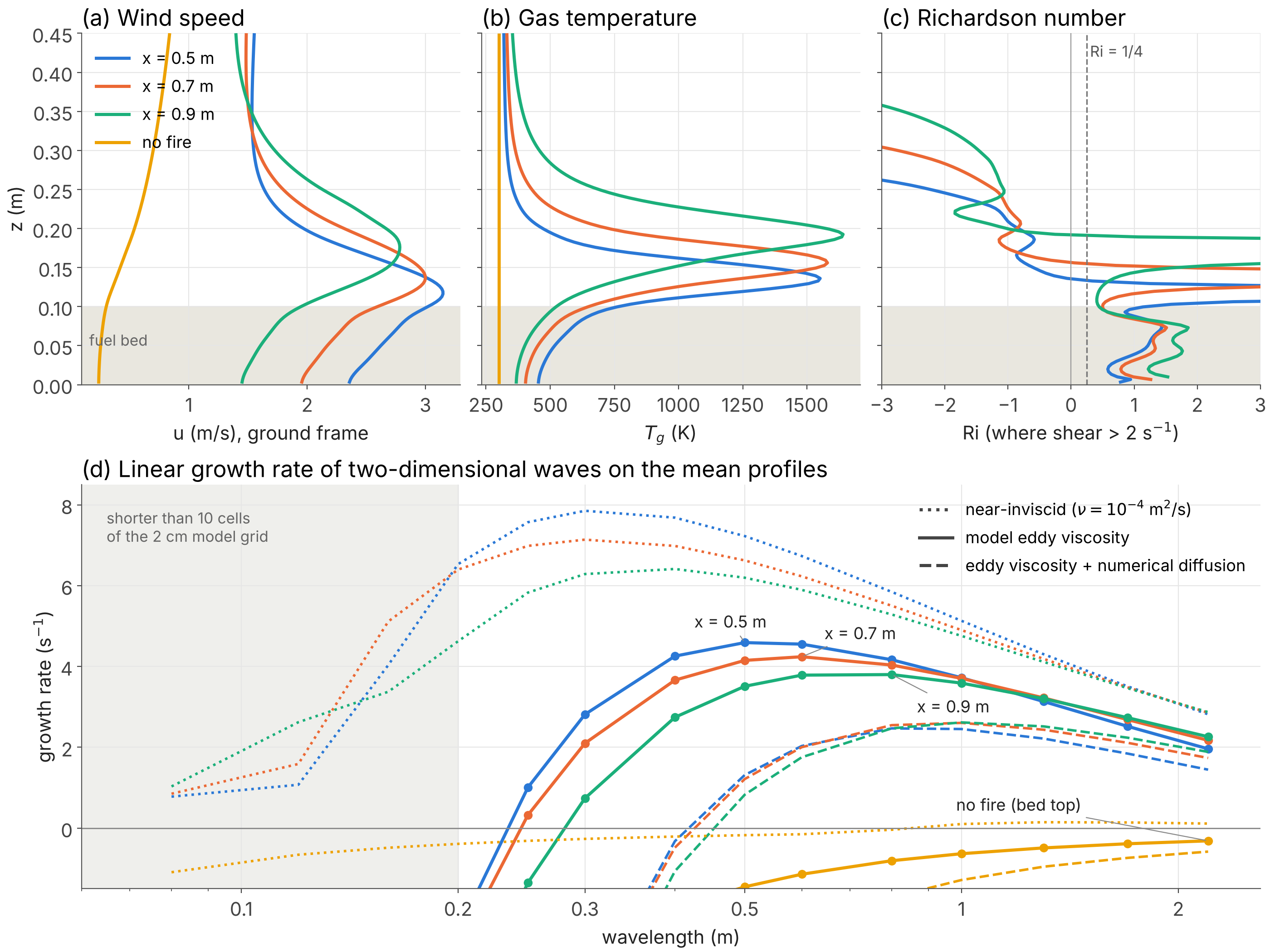}{\textwidth}
\caption{Shear instability of the mean flame sheet. (a)--(c) Time-averaged wind speed (ground frame), gas temperature and gradient Richardson number at $x=0.5$, 0.7 and 0.9~m in the reference flame run ($K^{fl}=0$, $U_\mathrm{ref}=1.5$~m/s, 2~cm grid), and the wind column over unburned fuel without a fire (yellow; neutral, $\mathrm{Ri}=0$, not shown in c). Shading marks the fuel bed; the dashed line in (c) is $\mathrm{Ri}=1/4$. (d) Growth rate of two-dimensional waves on these profiles against wavelength, from the linear stability problem with a near-inviscid viscosity (dotted), the model's eddy viscosity (solid) and the eddy viscosity plus 0.01~m$^2$/s for the numerical diffusion of the advection scheme (dashed); drag inside the bed is included. Waves shorter than 0.2~m (shaded) span fewer than 10 cells of the model grid.}
\label{fig:stability}
\end{figure}

\paragraph{Results.} Table~\ref{tab:stability} and Fig.~\ref{fig:stability} give the growth rates at $x=0.5$, 0.7 and 0.9~m along the sheet and, for comparison, for the wind column over unburned fuel without a fire. Friction lowers the peak growth by about 40\% (eddy viscosity) or 65\% (with the numerical diffusion), and shifts the fastest waves from 0.3--0.4~m to 0.5--1.0~m. The waves travel at 1.9--2.4~m/s. The sheet lies over the bed from $x\approx0.3$ to 1.05~m before the plume rises, so a disturbance crosses it in about 0.35~s and grows by $e^{1.5}\approx4.5$ with the eddy viscosity, by $e^{0.9}\approx2.5$ with the numerical diffusion as well, and about tenfold without either. Waves shorter than about 0.2~m span fewer than 10 cells of the model grid and are not represented in the model. Over unburned fuel the shear layer at the bed top is barely unstable without friction (0.14~s$^{-1}$ for waves about 1.3~m long) and stable with the model's eddy viscosity and drag.

\paragraph{Limitations.} The calculation uses the Boussinesq approximation with the local gas temperature, although the density changes fivefold across the sheet; it treats the sheet as parallel, although the sheet thickens and rises along $x$; and it considers only two-dimensional waves with axes across the wind. It indicates the scale and strength of the instability rather than exact growth rates.

\begin{table}[t]
\centering
\caption{Fastest-growing two-dimensional waves on the mean profiles: peak growth rate (s$^{-1}$), its wavelength (m, to the resolution of the wavelengths computed) and wave speed (m/s), for three viscosities.}
\label{tab:stability}
\small
\begin{tabular}{lccc}
\toprule
Profile & $\nu=10^{-4}$ m$^2$/s & eddy viscosity & eddy viscosity + 0.01 m$^2$/s \\
\midrule
Flame sheet, $x=0.5$ m & 7.9, 0.3, 2.4 & 4.6, 0.5, 2.2 & 2.5, 0.8, 2.1 \\
Flame sheet, $x=0.7$ m & 7.1, 0.3, 2.4 & 4.2, 0.6, 2.2 & 2.6, 1.0, 2.0 \\
Flame sheet, $x=0.9$ m & 6.4, 0.4, 2.2 & 3.8, 0.8, 2.0 & 2.6, 1.0, 1.9 \\
Bed top, no fire & 0.14, 1.3, 0.5 & stable & stable \\
\bottomrule
\end{tabular}
\end{table}

\end{appendices}

\bibliographystyle{plainnat}
\bibliography{references}

@article{Bebieva2020,
  author  = {Bebieva, Yana and Oliveto, Julia and Quaife, Bryan and Skowronski, Nicholas S. and Heilman, Warren E. and Speer, Kevin},
  title   = {Role of Horizontal Eddy Diffusivity within the Canopy on Fire Spread},
  journal = {Atmosphere},
  year    = {2020},
  volume  = {11},
  pages   = {672},
  doi     = {10.3390/atmos11060672}
}

@article{Bebieva2021,
  author  = {Bebieva, Yana and Speer, Kevin and White, Liam and Smith, Robert and Mayans, Gabrielle and Quaife, Bryan},
  title   = {Wind in a Natural and Artificial Wildland Fire Fuel Bed},
  journal = {Fire},
  year    = {2021},
  volume  = {4},
  number  = {2},
  pages   = {30},
  doi     = {10.3390/fire4020030}
}

@article{Finney2015,
  author  = {Finney, Mark A. and Cohen, Jack D. and Forthofer, Jason M. and McAllister, Sara S. and Gollner, Michael J. and Gorham, Daniel J. and Saito, Kozo and Akafuah, Nelson K. and Adam, Brittany A. and English, Justin D.},
  title   = {Role of buoyant flame dynamics in wildfire spread},
  journal = {Proceedings of the National Academy of Sciences},
  year    = {2015},
  volume  = {112},
  number  = {32},
  pages   = {9833--9838},
  doi     = {10.1073/pnas.1504498112}
}

@article{Tang2017,
  author  = {Tang, Wei and Gorham, Daniel J. and Finney, Mark A. and McAllister, Sara and Cohen, Jack and Forthofer, Jason and Gollner, Michael J.},
  title   = {An experimental study on the intermittent extension of flames in wind-driven fires},
  journal = {Fire Safety Journal},
  year    = {2017},
  volume  = {91},
  pages   = {742--748}
}

@article{Tang2019,
  author  = {Tang, Wei and Finney, Mark and McAllister, Sara and Gollner, Michael},
  title   = {An Experimental Study of Intermittent Heating Frequencies From Wind-Driven Flames},
  journal = {Frontiers in Mechanical Engineering},
  year    = {2019},
  volume  = {5},
  pages   = {34}
}

@article{MorvanFrangieh2018,
  author  = {Morvan, Dominique and Frangieh, Nicolas},
  title   = {Wildland fires behaviour: wind effect versus {Byram}'s convective number and consequences upon the regime of propagation},
  journal = {International Journal of Wildland Fire},
  year    = {2018},
  volume  = {27},
  pages   = {636--641},
  doi     = {10.1071/WF18014}
}

@incollection{Byram1959,
  author    = {Byram, George M.},
  title     = {Combustion of forest fuels},
  booktitle = {Forest Fire: Control and Use},
  editor    = {Davis, Kenneth P.},
  publisher = {McGraw-Hill},
  address   = {New York},
  year      = {1959},
  pages     = {61--89}
}

@article{Morton1956,
  author  = {Morton, B. R. and Taylor, G. I. and Turner, J. S.},
  title   = {Turbulent gravitational convection from maintained and instantaneous sources},
  journal = {Proceedings of the Royal Society of London A},
  year    = {1956},
  volume  = {234},
  pages   = {1--23}
}

@incollection{Raupach1996,
  author    = {Raupach, M. R. and Finnigan, J. J. and Brunet, Y.},
  title     = {Coherent eddies and turbulence in vegetation canopies: the mixing-layer analogy},
  booktitle = {Boundary-Layer Meteorology 25th Anniversary Volume, 1970--1995},
  publisher = {Springer},
  year      = {1996},
  pages     = {351--382}
}

@article{Porterie2000,
  author  = {Porterie, B. and Morvan, D. and Loraud, J. C. and Larini, M.},
  title   = {Firespread through fuel beds: Modeling of wind-aided fires and induced hydrodynamics},
  journal = {Physics of Fluids},
  year    = {2000},
  volume  = {12},
  pages   = {1762--1782}
}

@techreport{Rothermel1972,
  author      = {Rothermel, Richard C.},
  title       = {A mathematical model for predicting fire spread in wildland fuels},
  institution = {USDA Forest Service, Intermountain Forest and Range Experiment Station},
  number      = {INT-115},
  year        = {1972}
}

@article{RehmBaum1978,
  author  = {Rehm, Ronald G. and Baum, Howard R.},
  title   = {The equations of motion for thermally driven, buoyant flows},
  journal = {Journal of Research of the National Bureau of Standards},
  year    = {1978},
  volume  = {83},
  pages   = {297--308}
}

@article{Chorin1968,
  author  = {Chorin, Alexandre Joel},
  title   = {Numerical solution of the {Navier--Stokes} equations},
  journal = {Mathematics of Computation},
  year    = {1968},
  volume  = {22},
  pages   = {745--762}
}

@article{vanLeer1979,
  author  = {van Leer, Bram},
  title   = {Towards the ultimate conservative difference scheme. {V}. {A} second-order sequel to {Godunov}'s method},
  journal = {Journal of Computational Physics},
  year    = {1979},
  volume  = {32},
  pages   = {101--136}
}

@article{Hilpert1933,
  author  = {Hilpert, R.},
  title   = {W{\"a}rmeabgabe von geheizten {Dr{\"a}hten} und {Rohren} im {Luftstrom}},
  journal = {Forschung auf dem Gebiete des Ingenieurwesens},
  year    = {1933},
  volume  = {4},
  pages   = {215--224}
}

@book{Modest2013,
  author    = {Modest, Michael F.},
  title     = {Radiative Heat Transfer},
  edition   = {3rd},
  publisher = {Academic Press},
  year      = {2013}
}

@article{Lighthill1978,
  author  = {Lighthill, James},
  title   = {Acoustic streaming},
  journal = {Journal of Sound and Vibration},
  year    = {1978},
  volume  = {61},
  pages   = {391--418}
}

@inproceedings{Magnussen1977,
  author    = {Magnussen, B. F. and Hjertager, B. H.},
  title     = {On mathematical modeling of turbulent combustion with special emphasis on soot formation and combustion},
  booktitle = {Sixteenth Symposium (International) on Combustion},
  publisher = {The Combustion Institute},
  year      = {1977},
  pages     = {719--729}
}

@article{Currie2019,
  author  = {Currie, Miles and Speer, Kevin and Hiers, J. Kevin and O'Brien, Joseph J. and Goodrick, Scott and Quaife, Bryan},
  title   = {Pixel-level statistical analyses of prescribed fire spread},
  journal = {Canadian Journal of Forest Research},
  year    = {2019},
  volume  = {49},
  number  = {1},
  pages   = {18--26},
  doi     = {10.1139/cjfr-2017-0452}
}

@book{Finney2021,
  author    = {Finney, Mark A. and McAllister, Sara S. and Grumstrup, Torben P. and Forthofer, Jason M.},
  title     = {Wildland Fire Behaviour: Dynamics, Principles and Processes},
  publisher = {CSIRO Publishing},
  address   = {Clayton South, Victoria},
  year      = {2021}
}

@article{Fisher1937,
  author  = {Fisher, Ronald A.},
  title   = {The wave of advance of advantageous genes},
  journal = {Annals of Eugenics},
  year    = {1937},
  volume  = {7},
  pages   = {355--369}
}

@article{Huggett1980,
  author  = {Huggett, Clayton},
  title   = {Estimation of rate of heat release by means of oxygen consumption measurements},
  journal = {Fire and Materials},
  year    = {1980},
  volume  = {4},
  pages   = {61--65}
}

@article{BurkeSchumann1928,
  author  = {Burke, S. P. and Schumann, T. E. W.},
  title   = {Diffusion flames},
  journal = {Industrial and Engineering Chemistry},
  year    = {1928},
  volume  = {20},
  pages   = {998--1004}
}

@article{Schumann1929,
  author  = {Schumann, T. E. W.},
  title   = {Heat transfer: a liquid flowing through a porous prism},
  journal = {Journal of the Franklin Institute},
  year    = {1929},
  volume  = {208},
  pages   = {405--416}
}

@article{Michalke1964,
  author  = {Michalke, A.},
  title   = {On the inviscid instability of the hyperbolic-tangent velocity profile},
  journal = {Journal of Fluid Mechanics},
  year    = {1964},
  volume  = {19},
  pages   = {543--556}
}

@article{Miles1961,
  author  = {Miles, John W.},
  title   = {On the stability of heterogeneous shear flows},
  journal = {Journal of Fluid Mechanics},
  year    = {1961},
  volume  = {10},
  pages   = {496--508}
}

@article{Howard1961,
  author  = {Howard, Louis N.},
  title   = {Note on a paper of {John W. Miles}},
  journal = {Journal of Fluid Mechanics},
  year    = {1961},
  volume  = {10},
  pages   = {509--512}
}

@article{Hazel1972,
  author  = {Hazel, P.},
  title   = {Numerical studies of the stability of inviscid stratified shear flows},
  journal = {Journal of Fluid Mechanics},
  year    = {1972},
  volume  = {51},
  pages   = {39--61}
}

@book{Speer_Goodrick_2022,
  editor    = {Speer, Kevin and Goodrick, Scott},
  title     = {Wildland Fire Dynamics},
  publisher = {Cambridge University Press},
  address   = {Cambridge},
  year      = {2022}
}

@incollection{Verma2022,
  author    = {Verma, Salman and Ahmed, Mohamed and Trouv{\'e}, Arnaud},
  title     = {The Structure of Line Fires at Flame Scale},
  booktitle = {Wildland Fire Dynamics},
  editor    = {Speer, Kevin and Goodrick, Scott},
  publisher = {Cambridge University Press},
  address   = {Cambridge},
  year      = {2022},
  chapter   = {2},
  pages     = {35--61},
  doi       = {10.1017/9781108683241.002}
}

@article{MARCILLO2025110657,
  author  = {Marcillo, Omar and Lees, Jonathan M. and Yedinak, Kara and Bourne, Keith and Potter, Brian and Flanagan, Steven and O'Brien, Joseph and Paki, Joseph},
  title   = {Acoustic observations of a prescribed burn},
  journal = {Applied Acoustics},
  volume  = {235},
  pages   = {110657},
  year    = {2025},
  doi     = {10.1016/j.apacoust.2025.110657}
}

@article{Stuart1966,
  author  = {Stuart, J. T.},
  title   = {Double boundary layers in oscillatory viscous flow},
  journal = {Journal of Fluid Mechanics},
  volume  = {24},
  number  = {4},
  pages   = {673--687},
  year    = {1966},
  doi     = {10.1017/S0022112066000910}
}

@article{Riley2001,
  author  = {Riley, N.},
  title   = {Steady streaming},
  journal = {Annual Review of Fluid Mechanics},
  volume  = {33},
  pages   = {43--65},
  year    = {2001},
  doi     = {10.1146/annurev.fluid.33.1.43}
}

@article{Ahmed2024,
  author  = {Ahmed, Mohamed Mohsen and Trouv{\'e}, Arnaud and Forthofer, Jason M. and Finney, Mark A.},
  title   = {Simulations of flaming combustion and flaming-to-smoldering transition in wildland fire spread at flame scale},
  journal = {Combustion and Flame},
  volume  = {262},
  pages   = {113370},
  year    = {2024}
}

@article{TangMillerGollner2017,
  author  = {Tang, Wei and Miller, Colin H. and Gollner, Michael J.},
  title   = {Local flame attachment and heat fluxes in wind-driven line fires},
  journal = {Proceedings of the Combustion Institute},
  volume  = {36},
  number  = {2},
  pages   = {3253--3261},
  year    = {2017},
  doi     = {10.1016/j.proci.2016.06.064}
}

@article{SharplesHilton2020,
  author  = {Sharples, Jason J. and Hilton, James E.},
  title   = {Modeling vorticity-driven wildfire behavior using near-field techniques},
  journal = {Frontiers in Mechanical Engineering},
  volume  = {5},
  pages   = {69},
  year    = {2020},
  doi     = {10.3389/fmech.2019.00069}
}

@article{Simeoni2011,
  author  = {Simeoni, Albert and Bartoli, Philippe and Torero, Jos{\'e} L. and Santoni, Paul-Antoine},
  title   = {On the role of bulk properties and fuel species on the burning dynamics of pine forest litters},
  journal = {Fire Safety Science},
  volume  = {10},
  pages   = {1401--1414},
  year    = {2011},
  doi     = {10.3801/IAFSS.FSS.10-1401}
}

@article{Santoni2014,
  author  = {Santoni, Paul-Antoine and Bartoli, Philippe and Simeoni, Albert and Torero, Jos{\'e} L.},
  title   = {Bulk and particle properties of pine needle fuel beds -- influence on combustion},
  journal = {International Journal of Wildland Fire},
  volume  = {23},
  number  = {8},
  pages   = {1076--1086},
  year    = {2014},
  doi     = {10.1071/WF13079}
}

@article{CampbellLochrie2021,
  author  = {Campbell-Lochrie, Z. and Walker-Ravena, C. and Gallagher, M. and Skowronski, N. and Mueller, E. V. and Hadden, R. M.},
  title   = {Investigation of the role of bulk properties and in-bed structure in the flow regime of buoyancy-dominated flame spread in porous fuel beds},
  journal = {Fire Safety Journal},
  volume  = {120},
  pages   = {103035},
  year    = {2021}
}

@article{MorvanDupuy2004,
  author  = {Morvan, D. and Dupuy, J. L.},
  title   = {Modeling the propagation of a wildfire through a {Mediterranean} shrub using a multiphase formulation},
  journal = {Combustion and Flame},
  volume  = {138},
  number  = {3},
  pages   = {199--210},
  year    = {2004}
}

@article{mel-jen-gou-che2007,
title = {{A Physics-Based Approach to Modelling Grassland Fires}},
author = {William Mell and Mary Ann Jenkins and Jim Gould and
Phil Cheney},
journal = {International Journal of Wildland Fire},
volume = {16},
number = {1},
pages = {1--22},
year = {2007},
publisher = {CSIRO}
}

@article{coen2018some,
  title={Some requirements for simulating wildland fire behavior using
    insight from coupled weather—wildland fire models},
  author={Coen, Janice},
  journal={Fire},
  volume={1},
  number={1},
  pages={6},
  year={2018},
  publisher={MDPI}
}

@article{lin-rei-col-win2002,
author = {Rodman Linn and Jon Reisner and Jonah J.~Colman and Judith
Winterkamp},
title = {{Studying wildfire behavior using FIRETEC}},
journal = {International Journal of Wildland Fire},
volume = {11},
number = {4},
pages = {233--246},
year = {2002}
}

@article{cla-jen-coe-pac1996a,
title = {{A Coupled Atmosphere-Fire Model: Role of the Convective Froude
  Number and Dynamic Fingering at the Fireline}},
author = {Terry L.~Clark and Mary Ann Jenkins and Janice L.~Coen and
  David R.~Packham},
journal = {International Journal of Wildland Fire},
volume = {6},
number = {4},
pages = {177--190},
year = {1996},
publisher = {CSIRO}
}

\end{document}